\documentclass[11pt, a4paper]{article}
\usepackage{fullpage}
\usepackage[shortlabels]{enumitem}
\usepackage{amsmath,amsfonts,amssymb,amsthm,booktabs}
\usepackage[pdfstartview=FitH,pdfpagemode=UseNone,colorlinks=true,citecolor=blue,linkcolor=blue,urlcolor=black]{hyperref}
\usepackage[dvipsnames]{xcolor}
\usepackage{tikz}
\usetikzlibrary{arrows.meta,decorations.pathreplacing,calc}

\usepackage[capitalize,nameinlink,noabbrev,nosort]{cleveref}

\newtheorem{theorem}{Theorem}[section]
\newtheorem{lemma}[theorem]{Lemma}
\newtheorem{proposition}[theorem]{Proposition}
\newtheorem{corollary}[theorem]{Corollary}
\theoremstyle{definition}
\newtheorem{definition}[theorem]{Definition}
\theoremstyle{remark}
\newtheorem{remark}[theorem]{Remark}

\crefname{theorem}{Theorem}{Theorems}
\crefname{lemma}{Lemma}{Lemmas}
\crefname{proposition}{Proposition}{Propositions}
\crefname{corollary}{Corollary}{Corollaries}
\crefname{definition}{Definition}{Definitions}
\crefname{remark}{Remark}{Remarks}

\makeatletter
\newcommand{\clauselabel}[2]{\def\@currentlabel{(#1)}\label{#2}}
\makeatother

\providecommand{\poly}{\mathit{poly}}
\newcommand{\F}{\mathbb{F}}
\newcommand{\Q}{\mathbb{Q}}
\newcommand{\Z}{\mathbb{Z}}
\newcommand{\PM}{\mathrm{PM}}
\newcommand{\PMpre}{\mathrm{PM}^{\mathrm{pre}}}
\newcommand{\PMlin}{\mathrm{PM}^{\mathrm{lin}}}
\newcommand{\PMx}{\mathrm{PM}^{\oplus}}
\newcommand{\bit}{\operatorname{bit}}
\newcommand{\size}{\operatorname{size}}
\newcommand{\prt}{\operatorname{prt}}

\newcommand{\lc}[1]{\lceil\log_2 #1\rceil}

\newcommand{\ML}{\operatorname{ML}}
\newcommand{\sel}{\operatorname{sel}}

\newcommand{\cT}{\mathcal{T}}
\newcommand{\cB}{\mathcal{B}}
\newcommand{\cG}{\mathcal{G}}

\newcommand{\cE}{\mathcal{E}}
\newcommand{\scterm}[1]{{\textrm{#1}}}
\newcommand{\hit}{\scterm{Hitting}}
\newcommand{\signedhit}{\scterm{Signed Hitting}}
\newcommand{\weightedhit}{\scterm{Weighted Hitting}}
\newcommand{\frachit}{\scterm{Fractional Hitting}}
\newcommand{\signedfrachit}{\scterm{Signed Fractional Hitting}}
\newcommand{\oddhit}{\scterm{Odd Hitting}}
\newcommand{\modhit}[1]{\scterm{Mod~$#1$~Hitting}}
\newcommand{\HitX}{\hit(\oplus)}
\newcommand{\ResX}{\text{Res}(\oplus)}
\definecolor{sep}{RGB}{20,80,190}
\definecolor{incomp}{RGB}{190,30,45}
\definecolor{openc}{RGB}{120,120,120}

\newcommand{\email}[1]{\href{mailto:#1}{\texttt{#1}}}

\author{Grigorii Braulov\thanks{JetBrains Research, Cyprus. Email: \email{braulov2004@gmail.com}} 
    \and Yuval Filmus\thanks{Technion --- Israel Institute of Technology, Israel. Email: \email{yuvalfi@cs.technion.ac.il}} 
    \and Alexander V. Smal\thanks{JetBrains Research, Cyprus. Email: \email{avsmal@gmail.com}}}

\title{Hitting is Nullstellensatz in disguise}
\date{December 22, 2026}

\begin{document}

\maketitle

\begin{abstract}
Filmus, Hirsch, Riazanov, Smal, and Vinyals introduced the proof system \hit. They showed that it is quasi-polynomially simulated by tree-like Resolution and polynomially simulated by Extended Frege, and asked whether a weaker standard proof system polynomially simulates \hit. We show that \hit{} is polynomially equivalent to a fragment of unary Nullstellensatz with dual variables, and prove similar equivalences for related proof systems.

We then study weighted variants of \hit, in which the subcubes carry weights---namely signs, integers, nonnegative rationals, or arbitrary rationals. Cavalar, G\"o\"os, Riazanov, Sofronova, and Sokolov (personal communication) showed that \signedhit{} does not polynomially simulate \weightedhit. We settle all other pairwise simulations between these five systems. Finally, we consider \hit{} with affine subspaces in place of subcubes, showing that it is quasi-polynomially simulated by tree-like $\ResX$. We also report a result of Yang showing that \hit{} with affine subspaces is polynomially simulated by Extended Frege.
\end{abstract}

\clearpage
\tableofcontents
\clearpage

\section{Introduction}
\label{sec:introduction}

\hit{} is a proof system for refuting unsatisfiable CNFs. A \hit{} refutation of an unsatisfiable CNF $C_1 \land \cdots \land C_m$ is a collection of clauses $D_1,\dots,D_s$ such that
\begin{enumerate}[(a)]
\item each $D_i$ is a weakening of some $C_j$, and
\item every truth assignment falsifies exactly one $D_i$.
\end{enumerate}
Condition~(a) is syntactic and condition~(b) is straightforward to verify: if we associate with each $D_i$ the subcube of assignments that falsify it, the condition simply requires these subcubes to be pairwise disjoint and together cover all $2^n$ truth assignments (where $n$ is the number of variables).

The \hit{} proof system was introduced by Filmus et al.~\cite{HittingFull,HittingITCS}, who showed that \hit{} is quasi-polynomially simulated by tree-like Resolution, and that this cannot be improved to a polynomial simulation. A natural question is what standard proof system polynomially simulates \hit. The weakest system shown to do so in~\cite{HittingFull} was Extended Frege.

Recently, Uezato and Sonoda~\cite[Theorem~2.1]{UezatoSonoda} found that a much weaker system, bounded-depth threshold Frege (TC$^0$-Frege), polynomially simulates \hit. Because their simulation also allows binary-encoded integer weights, it covers \weightedhit{} as well.

\paragraph{\hit{} and Nullstellensatz.}
We show that \hit{} is polynomially simulated by unary NSR (Nullstellensatz with dual variables). In fact, it is polynomially equivalent to a fragment of this system (\Cref{sec:nsr}).

\paragraph{Weighted variants.}
We can rephrase condition~(b) as an algebraic identity requiring the indicators of the subcubes to sum to~$1$. This viewpoint suggests weighted variants of \hit{} in which each subcube carries a weight and the weighted sum of the indicators must equal~$1$. These variants differ only in the allowed weights:
\begin{center}\label{page:hitting-varaints}
\begin{tabular}{@{}ll@{}}
\toprule
system & weights\\
\midrule
\hit{} & all weights are $1$\\
\signedhit{} & $+1$ or $-1$\\
\weightedhit{} & integers\\
\frachit{} & nonnegative rationals\\
\signedfrachit{} & rationals\\
\modhit{p} & elements of $\F_p$\\
\bottomrule
\end{tabular}
\end{center}
\modhit{2} is called \oddhit{} in~\cite{HittingFull}, as every assignment must falsify an odd number of clauses. Each variant is equivalent to a fragment of Nullstellensatz (\Cref{thm:variants-nsr}).

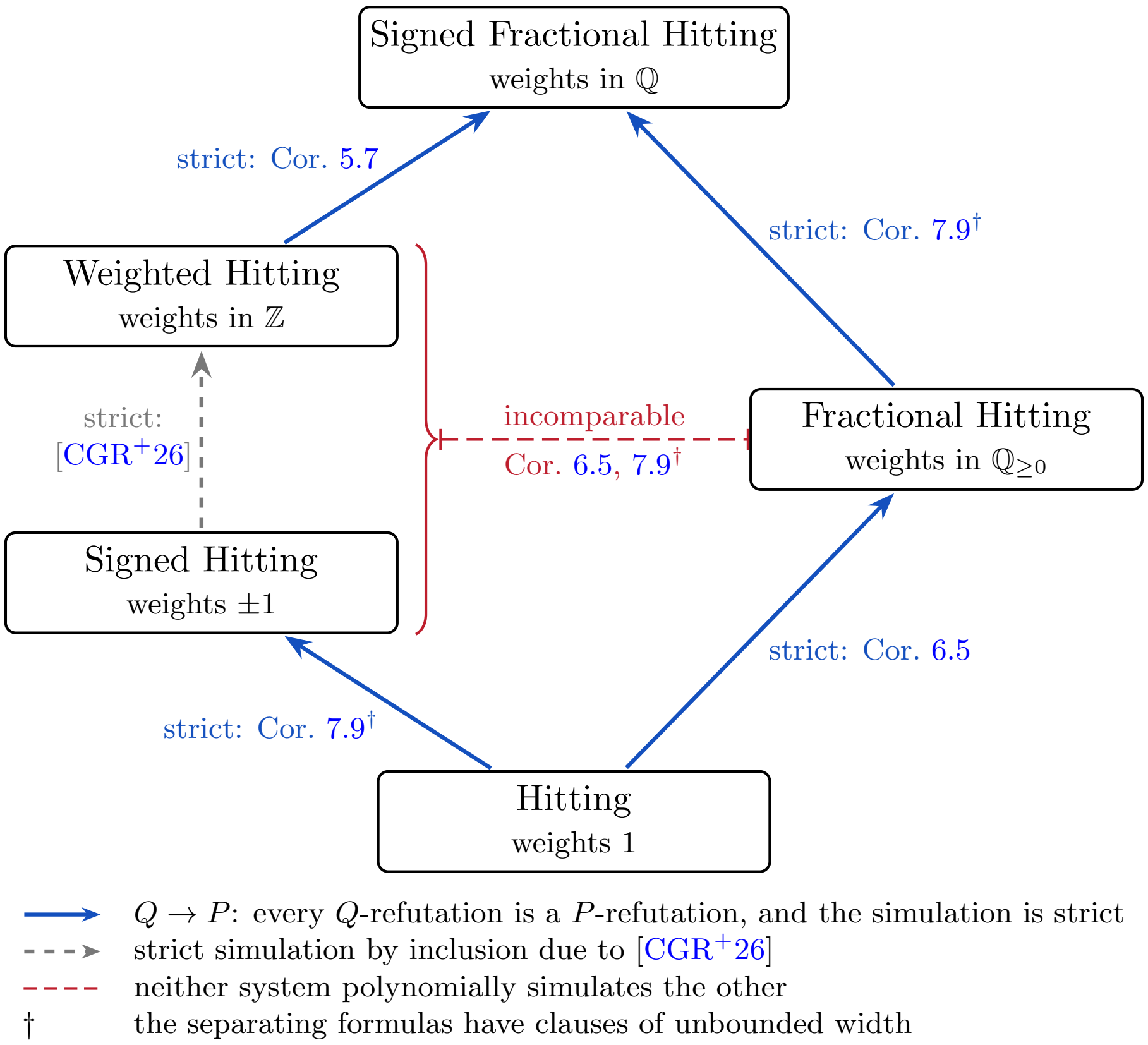
\begin{figure}[ht]
\centering
\begin{tikzpicture}[
  sysbox/.style={draw, rounded corners=3pt, thick, fill=white, minimum width=4.1cm, minimum height=1.05cm,
    align=center, inner sep=3pt},
  incl/.style={-{Stealth[length=2.8mm]}, very thick, shorten >=1pt, shorten <=1pt},
  lbl/.style={font=\footnotesize, inner sep=2pt, align=center}
]
\node[sysbox] (H)   at (0,0)      {\hit\\[-1pt] {\footnotesize weights $1$}};
\node[sysbox] (SH)  at (-3.9,2.5) {\signedhit\\[-1pt] {\footnotesize weights $\pm1$}};
\node[sysbox] (WH)  at (-3.9,5.5) {\weightedhit\\[-1pt] {\footnotesize weights in $\Z$}};
\node[sysbox] (FH)  at (3.9,4.0)  {\frachit\\[-1pt] {\footnotesize weights in $\Q_{\ge0}$}};
\node[sysbox] (SFH) at (0,8.0)    {\signedfrachit\\[-1pt] {\footnotesize weights in $\Q$}};
\draw[incl, sep] (H) -- node[lbl, text=sep, below left] {strict: Cor.~\ref{cor:fhsh}$^\dagger$} (SH);
\draw[incl, openc, dashed] (SH) -- node[lbl, text=openc, left] {strict:\\ \cite{SignedWeighted}} (WH);
\draw[incl, sep] (WH) -- node[lbl, text=sep, above left] {strict: Cor.~\ref{cor:sfh}} (SFH);
\draw[incl, sep] (H) -- node[lbl, text=sep, below right] {strict: Cor.~\ref{cor:fh}} (FH);
\draw[incl, sep] (FH) -- node[lbl, text=sep, above right] {strict: Cor.~\ref{cor:fhsh}$^\dagger$} (SFH);
\draw[incomp, thick, decorate, decoration={brace, amplitude=6pt}]
  ($(WH.north east)+(0.18,0)$) -- ($(SH.south east)+(0.18,0)$) coordinate[midway, xshift=7pt] (tip);
\draw[incomp, thick, dash pattern=on 5pt off 2.5pt, {Bar[width=2.2mm]}-{Bar[width=2.2mm]}]
  (tip) -- node[lbl, text=incomp, above] {incomparable}
  node[lbl, text=incomp, below] {Cor.~\ref{cor:fh}, \ref{cor:fhsh}$^\dagger$} (FH.west);
\end{tikzpicture}

\medskip
\footnotesize
\begin{tabular}{@{}l@{\quad}l@{}}
\tikz[baseline=-0.6ex]\draw[-{Stealth[length=2mm]}, very thick, sep] (0,0)--(0.8,0);
 & $Q\to P$: every $Q$-refutation is a $P$-refutation, and the simulation is strict\\
\tikz[baseline=-0.6ex]\draw[-{Stealth[length=2mm]}, very thick, openc, dashed] (0,0)--(0.8,0);
 & strict simulation by inclusion due to~\cite{SignedWeighted}\\
\tikz[baseline=-0.6ex]\draw[thick, incomp, dash pattern=on 4pt off 2pt] (0,0)--(0.8,0);
 & neither system polynomially simulates the other\\
$\dagger$ & the separating formulas have clauses of unbounded width
\end{tabular}
\caption{Polynomial simulations between \hit{} and its weighted variants. All arrows are strict. The strictness of the dashed one is due to~\cite{SignedWeighted}. \frachit{} is incomparable with \signedhit{} and with \weightedhit.}
\label{fig:map}
\end{figure}

\Cref{fig:map} summarizes the relationships among the first five systems. Each arrow represents a polynomial simulation by inclusion, and every arrow is strict. \frachit{} is incomparable with both \signedhit{} and \weightedhit. The strictness of the arrow from \signedhit{} to \weightedhit{} is due to
Cavalar, G\"o\"os, Riazanov, Sofronova, and Sokolov~\cite{SignedWeighted}. We prove all other relations here.

\paragraph{Separations.} Our main tool is a family of constant-width unsatisfiable formulas $\PMx_p$ that encode the perfect matching principle for $K_{p-1,2p-1}$. In a perfect matching every vertex has exactly one edge. So counting the edges from the left side gives $p-1$, and counting them from the right side gives $2p-1$. The two counts differ by $p$. Over $\Q$, we can divide by $p$ to obtain short refutations with rational weights. Over $\F_p$, however, the two counts agree. Reducing any integer refutation modulo $p$ and applying a degree lower bound shows that it must be exponentially long.
This separates \signedfrachit{} and \frachit{} from \weightedhit{} (\Cref{sec:sfh,sec:fh}). The perfect matching formulas for $K_{a,a+2}$ separate \signedhit{} from \frachit{} (\Cref{sec:fhsh}). Finally, known degree lower bounds, lifted in the same way, show that the systems \modhit{p} for different primes~$p$ are pairwise incomparable, and that \weightedhit{} does not polynomially simulate any of them (\Cref{sec:modp}).

\paragraph{Affine \hit.} The system $\HitX$ of~\cite{HittingFull} partitions the Boolean cube into affine subspaces over $\F_2$ instead of subcubes. We show that every partition into $m$ affine subspaces is refined by a parity decision tree with $2^{O(\log^3 m)}$ leaves, so tree-like $\ResX$ quasi-polynomially simulates $\HitX$.
We also sketch a proof, due to Yang~\cite{YangEF}, that Extended Frege polynomially simulates $\HitX$ (\Cref{sec:affine}).

\paragraph{Organization.} \Cref{sec:prelim} gives the definitions. \Cref{sec:nsr} relates \hit{} and its variants to Nullstellensatz. \Cref{sec:map} states the map of simulations. \Cref{sec:sfh,sec:fh,sec:fhsh,sec:modp} prove the separations. \Cref{sec:affine} is about $\HitX$. \Cref{sec:open} lists open problems.

\section{Preliminaries}
\label{sec:prelim}

\subsection{Clauses and subcubes}

A CNF $F$ over variables $x_1,\dots,x_n$ is a set of clauses, none of which contains both a literal and its negation. We identify each clause $D$ with the partial assignment that falsifies it, and denote by $Q_D\subseteq\{0,1\}^n$ the set of total assignments falsifying $D$---a subcube of codimension $|D|$, where $|D|$ is the \emph{width} of $D$. A clause $D$ is a \emph{weakening} of a clause $C$ if $C\subseteq D$ as sets of literals, or equivalently, if $Q_D\subseteq Q_C$.

The indicator of $Q_D$ is the polynomial
\[
  \chi_D=\prod_{x_k\in D}(1-x_k)\prod_{\bar x_k\in D}x_k
\]
of degree $\deg\chi_D=|D|$. Note that if $D$ is a weakening of $C$, then $\chi_D=\chi_C\cdot\chi_{D\setminus C}$.

\subsection{\hit{} and its weighted variants}\label{sec:hitting-defs}

\begin{definition}\label{def:ref}
Let $R$ be $\Z$, $\Q$ or a finite field $\F_p$. An \emph{$R$-weighted hitting refutation} of $F$ is a list
$(w_1,D_1),\dots,(w_s,D_s)$ with the following properties:
\begin{enumerate}[(a)]
\item each $w_i$ is a nonzero element of $R$;
\item each $D_i$ is a weakening of a clause of $F$;
\item for every $\alpha\in\{0,1\}^n$,
\[
  \sum_{i=1}^{s}w_i\cdot \chi_{D_i}(\alpha)=1\ \text{ in } R.
\]
\end{enumerate}
The pairs $(w_i,D_i)$ are the \emph{terms}. The \emph{width} of the refutation is $\max_i|D_i|$. Clauses may repeat.
\end{definition}

Each of the systems \hit, \signedhit, \weightedhit, \frachit, \signedfrachit, and \modhit{p} is an $R$-weighted hitting refutation with weights restricted as in the table of the introduction on page~\pageref{page:hitting-varaints}. In particular, a \hit{} refutation is simply a partition of $\{0,1\}^n$ into subcubes $Q_{D_i}$.

\paragraph{Size.} For a rational number $a/b$ in lowest terms ($b\ge1$), let
$\bit(a/b)=\lceil\log_2(1+|a|)\rceil+\lceil\log_2(1+b)\rceil$. The \emph{size} of a refutation $\pi=(w_i,D_i)_{i\le s}$ is
\[
  \size(\pi)=\sum_{i=1}^{s}\bit(w_i).
\]
Since every nonzero weight has $\bit(w_i)\ge2$, we always have $\size(\pi)\ge2s$. For \hit{} and \signedhit, $\size(\pi)=2s$, so the size is just the number of terms up to a factor of~$2$. We do not count the widths $|D_i|$. Since $|D_i|\le n$, counting them would increase the size by a factor of at most $n+1$. We use this measure for all systems (except \modhit{p}, which we measure by the number of terms).

\begin{definition}
A system $P$ \emph{polynomially simulates} a system $Q$, written $Q\le_pP$, if there is a polynomial $q$ such that for every CNF $F$ and every $Q$-refutation $\pi$ of $F$, there exists a $P$-refutation of $F$ of size at most $q(\size(\pi)+n)$, where $n$ is the number of variables of $F$.
We write $Q<_pP$ if $Q\le_pP$ and $Q$ does not polynomially simulate $P$.
A \emph{separation} of $Q$ from $P$ is a family of unsatisfiable CNFs with $Q$-refutations of size polynomial in the number of variables such that every $P$-refutation has size superpolynomial in the number of variables.
\end{definition}

Since $\{1\}\subseteq\{\pm1\}\subseteq\Z\subseteq\Q$ and $\{1\}\subseteq\Q_{\ge0}\subseteq\Q$,
every \hit{} refutation is both a \signedhit{} and a \frachit{} refutation, every \signedhit{} refutation is a \weightedhit{} refutation, and every \weightedhit{} or \frachit{} refutation is a \signedfrachit{} refutation, all with the same size. Hence
\begin{gather*}
\hit\le_p \signedhit\le_p \weightedhit\le_p \signedfrachit,\\
\hit\le_p \frachit\le_p \signedfrachit.
\end{gather*}
Note that \frachit{} does not contain \signedhit.

\begin{remark}\label{rem:robust}
All separations in this paper are robust: in each of them, the stronger system has refutations of size polynomial in the number of variables, whereas the lower bound for the weaker system bounds the number of terms directly. Consequently, each separation also holds:
\begin{itemize}
\item when the size also counts the widths $|D_i|$ of the terms;
\item when we ask only for the existence of a short refutation, or ask for a polynomial-time translation.
\end{itemize}
All polynomial simulations in this paper can be computed in polynomial time.
\end{remark}

\subsection{Nullstellensatz}

We work with polynomials over a field $\F$ in variables $t_1,\dots,t_N$, and let $B$ be the ideal generated by the Boolean axioms $t_j^2-t_j$. Every polynomial $f$ is congruent modulo $B$ to a unique multilinear polynomial $\ML(f)$, obtained by replacing each power $t_j^k$ ($k\ge1$) with $t_j$. Then $\deg\ML(f)\le\deg f$, and $f-\ML(f)=\sum_jr_j(t_j^2-t_j)$ for some polynomials $r_j$ with $\deg r_j\le\deg f-2$. Moreover, any two polynomials that agree on $\{0,1\}^N$ are congruent modulo $B$.

Let $A$ be a set of polynomials, the \emph{axioms}. A polynomial $f$ is \emph{$d$-derivable} from $A$ if
\[
  f\equiv\sum_{a\in A}q_a\cdot a \pmod B\qquad\text{for some polynomials } q_a \text{ with } \deg q_a+\deg a\le d .
\]
An \emph{NS refutation of $A$ of degree $d$} shows that $1$ is $d$-derivable from $A$. For a CNF $F$ we take
$A=\{\chi_C:C\in F\}$. An $\F$-weighted hitting refutation of $F$ of width $d$ is an NS refutation of degree $d$,
since $\chi_D=\chi_{D\setminus C}\cdot\chi_C$ when $C\subseteq D$. We use two simple facts.
\begin{enumerate}[label=(D\arabic*)]
\item\label{it:closure} The $d$-derivable polynomials form a vector space that contains $B$. If $f$ is $k$-derivable
and $\deg r\le d-k$, then $r\cdot f$ is $d$-derivable.
\item\label{it:design} \emph{Designs.} Let $\cE$ be a linear functional on the multilinear polynomials of degree at
most $d$. Suppose that $\cE(1)=1$ and that $\cE(\ML(ma))=0$ for every $a\in A$ and every multilinear monomial $m$
with $\deg m+\deg a\le d$. Then $A$ has no NS refutation of degree $d$. Indeed, if $1\equiv\sum_aq_aa\pmod B$ with $\deg q_a+\deg a\le d$, then $1=\ML\bigl(\sum_aq_aa\bigr)$. Since $\ML$ is linear and $\ML(ma)=\ML(\ML(m)a)$ with $\deg\ML(m)\le\deg m$, the right-hand side is a linear combination of polynomials $\ML(ma)$ of the form above. Applying $\cE$ therefore gives $1=0$.
\end{enumerate}

NSR (Nullstellensatz with dual variables) is defined in \Cref{sec:nsr}.

\subsection{XOR lifting}
\label{sec:xor}

\begin{definition}\label{def:xor}
Let $F$ be a CNF over $z_1,\dots,z_n$. The CNF $F\circ\oplus$ has $2n$ variables $\{y_{k,0},y_{k,1}\}_{k=1}^n$ and is obtained from $F$ by replacing each $z_k$ with $y_{k,0}\oplus y_{k,1}$ and expanding into a CNF. Precisely, let $C$ be a clause of width $w$ that is false exactly when $z_{k_j}=b_j$ for $j=1,\dots,w$. For each $\beta\in\{0,1\}^w$ let $C_\beta$ be the clause of width $2w$ that is false exactly when $y_{k_j,0}=\beta_j$ and $y_{k_j,1}=\beta_j\oplus b_j$ for all $j$. Then $F\circ\oplus=\{C_\beta:C\in F,\ \beta\in\{0,1\}^{|C|}\}$.
\end{definition}

For an assignment $y$ let $z(y)$ be given by $z_k=y_{k,0}\oplus y_{k,1}$. The subcubes $Q_{C_\beta}$ are
disjoint, and their union is the set of $y$ such that $z(y)$ falsifies $C$. Indeed, $z(y)$ falsifies $C$ exactly when
$y_{k_j,1}=y_{k_j,0}\oplus b_j$ for all $j$, and then $\beta=(y_{k_j,0})_j$ is the only pattern that fits. So
\begin{equation}\label{eq:xor}
  \sum_{\beta\in\{0,1\}^w}\chi_{C_\beta}(y)=\chi_C\bigl(z(y)\bigr)\qquad\text{for every } y.
\end{equation}
If $D$ is a weakening of $C$, then every clause of $D\circ\oplus$ is a weakening of a clause of $C\circ\oplus$, as seen by restricting the pattern to the variables of $C$.

\begin{lemma}\label{lem:lift}
Suppose $F$ has an $R$-weighted hitting refutation with $s$ terms of width at most $W$. Replacing each term $(w,D)$ by the terms $(w,D_\beta)$ for all $\beta$ yields an $R$-weighted hitting refutation of $F\circ\oplus$ with at most $2^Ws$ terms, width at most $2W$, and the same weights.
\end{lemma}
\begin{proof}
By~\eqref{eq:xor}, the new sum at $y$ equals the old sum at $z(y)$, which is $1$. Each $D_\beta$ is a weakening of a
clause of $F\circ\oplus$ by the remark above.
\end{proof}

\subsection{The formulas}
\label{sec:formulas}

Let $G$ be a bipartite graph with sides $L$ and $R$, edge set $E$, and vertex set $V$. For a vertex $v$, let $E(v)$ be the set of edges incident to $v$, and write $\Delta_v=|E(v)|$. All formulas below encode the existence of a perfect matching in $G$, and are therefore unsatisfiable when $|L|\ne|R|$.

\paragraph{The standard encoding.} The CNF $\PM_G$ has a variable $z_e$ for every edge $e$. For every vertex $v$ it has the clause $\mathrm{ALO}_v=\bigvee_{e\ni v}z_e$ (at least one edge incident to $v$). For every pair of distinct edges $e,e'$ incident to $v$ it has the clause $\mathrm{AMO}_{v,e,e'}=\bar z_e\lor\bar z_{e'}$ (at most one edge incident to $v$). In this notation, the bijective pigeonhole principle is $\PM_{K_{n,n+1}}$.

\paragraph{The prefix encoding.} For every vertex $v$ fix an order $e_{v,1},\dots,e_{v,\Delta_v}$ of $E(v)$. Each edge $e$ has a variable $x_e$, and each vertex $v$ has \emph{prefix variables} $s_{v,1},\dots,s_{v,\Delta_v}$, where $s_{v,i}$ indicates that at least one of $e_{v,1},\dots,e_{v,i}$ is in the matching. The CNF $\PMpre(G)$ has the following clauses for every vertex $v$:
\label{page:P1-P4}
\phantomsection\clauselabel{P1}{it:P1}\clauselabel{P2}{it:P2}\clauselabel{P3}{it:P3}\clauselabel{P4}{it:P4}%
\begin{align*}
  &\text{(P1)}\quad \bar x_{e_{v,1}}\lor s_{v,1},\qquad \bar s_{v,1}\lor x_{e_{v,1}}
     &&(s_{v,1}\leftrightarrow x_{e_{v,1}}),\\
  &\text{(P2)}\quad \bar s_{v,i-1}\lor s_{v,i},\qquad \bar x_{e_{v,i}}\lor s_{v,i},\qquad \bar s_{v,i}\lor s_{v,i-1}\lor x_{e_{v,i}}
     &&(s_{v,i}\leftrightarrow s_{v,i-1}\lor x_{e_{v,i}}),\\
  &\text{(P3)}\quad \bar s_{v,i-1}\lor \bar x_{e_{v,i}}
     &&(\text{at most one edge at } v),\\
  &\text{(P4)}\quad s_{v,\Delta_v}
     &&(\text{at least one edge at } v),
\end{align*}
where (P2) and (P3) are taken for $2\le i\le\Delta_v$.
It has $3|E|$ variables, and its clauses have width at most~$3$.

\paragraph{The linear encoding.} The set of polynomials $\PMlin(G)$ consists of the \emph{vertex axioms} and the \emph{collision axioms}
\[
  \ell_v=\sum_{e\in E(v)}x_e-1\quad(v\in V),\qquad\qquad x_ex_{e'}\quad(e\ne e'\text{ share a vertex}).
\]
We will use this encoding for NS degree bounds.

\begin{definition}\label{def:phi}
For a prime $p$, let $\PMx_p=\PMpre(K_{p-1,2p-1})\circ\oplus$, for any choice of orders.
\end{definition}

The formula $\PMx_p$ has $n_p=6(p-1)(2p-1)$ variables and fewer than $80p^2$ clauses, of width at most~$6$.

\paragraph{Counting identities.} Depending on the encoding, for a vertex $v$ we define $A_v$ as follows:
\[
  A_v=1-\sum_{e\in E(v)}z_e \quad\text{for }\PM_G,\qquad
  A_v=1-\sum_{e\in E(v)}x_e \quad\text{for }\PMpre(G).
\]
So $A_v$ is $1$ minus the number of chosen edges at $v$. The upper bounds of \Cref{sec:sfh,sec:fhsh}
both rely on a single simple count.

\begin{lemma}\label{lem:count}
Let $|R|-|L|=k\ge1$. Then for every assignment
\[
  \sum_{r\in R}A_r-\sum_{u\in L}A_u=k .
\]
Let $F$ be a CNF over the variables of $G$ (and maybe other variables). Suppose that for every vertex $v$ we have
$A_v=\sum_tc_{v,t}\chi_{D_{v,t}}$ on all assignments, where each $c_{v,t}$ is a nonzero integer and each $D_{v,t}$ is a
weakening of a clause of $F$. Then the terms $(c_{r,t}/k,D_{r,t})$ for $r\in R$ and $(-c_{u,t}/k,D_{u,t})$ for $u\in L$
form a $\Q$-weighted hitting refutation of $F$. If $k=1$ and all $c_{v,t}=\pm1$, it is a \signedhit{} refutation.
\end{lemma}

\begin{proof}
Let $N$ be the number of chosen edges, that is, of edges $e$ with $z_e=1$ (for $\PM_G$) or $x_e=1$ (for $\PMpre(G)$). Every edge has one endpoint in $L$ and one in $R$, so $\sum_{r\in R}(1-A_r)=N=\sum_{u\in L}(1-A_u)$. The difference between the two sums of $A_v$ is therefore $|R|-|L|=k$. Substituting the expressions for $A_v$ and dividing by $k$ yields the claimed refutation.
\end{proof}

The next two lemmas write $A_v$ for a fixed vertex $v$ of degree $d$ in this form for the two encodings. For the standard encoding, order the edges at $v$ as $e_1,\dots,e_d$ (in any way), and put
\[
\mathrm{AMO2}_v=\sum_{1\le i<j\le d}z_{e_i}z_{e_j}.
\]

\begin{lemma}\label{lem:vertex}
On $\{0,1\}^E$,
\[
A_v=\chi_{\mathrm{ALO}_v}-\sum_{1\le i<j\le d}\chi_{T_{v,i,j}},\qquad
\mathrm{AMO2}_v=\sum_{1\le i<j\le d}\chi_{\mathrm{AMO}_{v,e_i,e_j}},
\]
where $T_{v,i,j}$ is the partial assignment $z_{e_1}=\dots=z_{e_{i-1}}=0$, $z_{e_i}=1$, $z_{e_j}=1$. It extends the
falsifying assignment of $\mathrm{AMO}_{v,e_i,e_j}$.
\end{lemma}

\begin{proof}
Let $k$ be the number of edges at $v$ with $z_e=1$. If $k=0$, both sides of the first identity are $1$. If $k\ge1$,
then $\chi_{\mathrm{ALO}_v}=0$. Also $\chi_{T_{v,i,j}}=1$ exactly when $e_i$ is the first chosen edge and $e_j$ is
chosen. This happens for $k-1$ pairs. So the right side is $1-k=A_v$. The second identity is the definition.
\end{proof}

\begin{lemma}\label{lem:local}
Fix a vertex $v$ of $G$, and write $d=\Delta_v$, $x_i=x_{e_{v,i}}$ and $s_i=s_{v,i}$. Set $s_0:=0$, and let $g_i=s_i-s_{i-1}-x_i$ for $1\le i\le d$. Then
\begin{equation}\label{eq:telescope}
  A_v=(1-s_d)+\sum_{i=1}^{d}g_i .
\end{equation}
Moreover, $1-s_d=\chi_{s_d}$ is the indicator of clause~\ref{it:P4}, and each $g_i$ is a sum of terms $c\cdot \chi_{D}$, where $D$ is a weakening of a clause of $\PMpre(G)$ at $v$ and $c\in\{\pm1,-2\}$: two terms for $i=1$ and five terms for $i\ge2$.
\end{lemma}

\begin{proof}
The sum $\sum_i(s_i-s_{i-1})$ telescopes to $s_d$, so the right-hand side of~\eqref{eq:telescope} is $1-\sum_ix_i=A_v$.

The function $g_i$ depends only on $s_{i-1},x_i,s_i$, so $g_i=\sum_\alpha g_i(\alpha)\chi_\alpha$, where $\alpha\in\{0,1\}^3$ runs over the assignments to these variables and $\chi_\alpha$ is the indicator of $(s_{i-1},x_i,s_i) = \alpha$. If $\alpha$ satisfies the clauses \ref{it:P1}--\ref{it:P3} for this~$i$, then $s_i=s_{i-1}\lor x_i$ and not both $s_{i-1}$ and $x_i$ are $1$, so $s_i=s_{i-1}+x_i$ and $g_i(\alpha)=0$. Hence every $\alpha$ with $g_i(\alpha)\ne0$ falsifies one of these clauses $C$, and $\chi_\alpha$ is $\chi_{D}$ for a weakening $D$ of~$C$. Writing $\alpha$ as $(s_{i-1},x_i,s_i)$, the nonzero values are $g_i(001)=1$, $g_i(010)=g_i(100)=g_i(111)=-1$ and $g_i(110)=-2$. For $i=1$ only $001$ and $010$ occur.
\end{proof}

\section{\hit{} and Nullstellensatz}
\label{sec:nsr}

Consider an unsatisfiable CNF $F=\{C_1,\dots,C_m\}$ over variables $x_1,\dots,x_n$. 
Recall that a \hit{} refutation of $F$ is a refutation $(w_i,D_i)_{i\le s}$ in the sense of \Cref{def:ref} with all $w_i=1$: each $D_i$ is a weakening of some $C_j$, and every assignment falsifies exactly one $D_i$. We write it simply as $D_1,\dots,D_s$.

In this section we measure a \hit{} refutation $D_1,\dots,D_s$ by two parameters: its \emph{size}, which is simply the number $s$ of clauses, and its \emph{width}, which is the maximal width of a clause $D_i$. The size defined in \Cref{sec:prelim} is $2s$, so the two measures differ only by a factor of~$2$.

We use dual variables $\bar x_k$ that stand for $1-x_k$. For a clause $D$ let
\[
 \hat\chi_D=\prod_{x_k\in D}\bar x_k\prod_{\bar x_k\in D}x_k
\]
be the monomial over $x_k,\bar x_k$ that represents the assignments falsifying clause $D$. For example, $\hat\chi_{x_1\lor\bar x_2\lor x_3}=\bar x_1x_2\bar x_3$. The substitution $\bar x_k:=1-x_k$ turns $\hat\chi_D$ into $\chi_D$. Let $D_i$ be a weakening of $C_{j(i)}$. Then a \hit{} refutation becomes an identity
\[
 1 = \sum_{i=1}^s \hat\chi_{D_i} = \sum_{i=1}^s \hat\chi_{D_i\setminus C_{j(i)}}\cdot \hat\chi_{C_{j(i)}}
\]

We can view this identity as an implicit version of an NSR proof: the identity holds modulo the relations $\bar{x}_k = 1 - x_k$. An explicit NSR proof has the form
\[
 1 = \sum_{j=1}^m P_j \hat\chi_{C_j} + \sum_{k=1}^n \bigl[Q_k (x_k + \bar{x}_k - 1) + U_k(x_k^2-x_k) + V_k(\bar{x}_k^2-\bar{x}_k) \bigr],
\]
where the identity is an identity of polynomials over the variables $x_k,\bar{x}_k$. In the terms of \Cref{sec:prelim}, this is an NS refutation over the variables $x_k,\bar x_k$ with the axioms $\hat\chi_{C_j}$ and $x_k+\bar x_k-1$. The last two terms are the Boolean axioms.
In \emph{unary NSR}, the coefficients are integers, and the size counts each coefficient $c$ as $|c|$ monomials.
In general, the \emph{size} of an NSR refutation is the total bit length of its nonzero coefficients, where each coefficient $a/b$ costs $\bit(a/b)$ as in \Cref{sec:prelim}. Over $\F_p$ we count the monomials. Coefficients written in unary are counted as above.

The following lemma allows us to convert such an implicit NSR proof into an explicit one, with only a polynomial blow-up in size and a linear blow-up in degree.
The lemma uses the following two pieces of terminology:
\begin{itemize}
    \item A polynomial over variables $x_k,\bar{x}_k$ is \emph{succinct} if it is multilinear and no monomial is divisible by $x_k \bar{x}_k$.
    \item An assignment to $x_1,\dots,x_n,\bar{x}_1,\dots,\bar{x}_n$ is \emph{valid} if 
    $(x_k,\bar{x}_k) \in \{(0,1),(1,0)\}$ for each $k$.
\end{itemize}
The \emph{sparsity} $\sigma(P)$ of a polynomial $P$ is the number of its monomials (over $x_1,\dots,x_n,\bar x_1,\dots,\bar x_n$) with nonzero coefficients.

\begin{lemma} \label{lem:filling}
Let $P$ be a succinct polynomial over variables $x_1,\dots,x_n,\bar{x}_1,\dots,\bar{x}_n$ of degree $d = \deg P$ and sparsity $\sigma = \sigma(P)$ such that $P=0$ for any valid assignment.

We can find succinct polynomials $Q_1,\dots,Q_n$, where $Q_k$ does not involve $x_k,\bar{x}_k$, such that the following identity of polynomials holds:
\[
 P = \sum_{k=1}^n Q_k (x_k + \bar{x}_k - 1).
\]
Furthermore:
\begin{enumerate}[(a)]
\item The total sparsity of all $Q_k$ is $\poly(\sigma)$.
\item Each $Q_k$ has degree $O(d)$.
\item The coefficients of each $Q_k$ are bounded in magnitude by the sum of magnitudes of the coefficients of $P$.
\end{enumerate}
\end{lemma}

The proof of \Cref{lem:filling} is algorithmic, and it can be used to check whether indeed $P=0$ for every valid assignment.

\begin{proof}
The proof is by induction on $n$. We will bound the total sparsity by $\sigma^\alpha - \sigma$ and the degree by $\beta d$, for some $\alpha,\beta>1$ to be determined.

If $P = 0$, there is nothing to prove, so suppose that $P \neq 0$.
For each $k$, we can write
\[
 P = P_{k,*} + \bar{x}_k P_{k,0} + x_k P_{k,1},
\]
where $P_{k,*},P_{k,0},P_{k,1}$ don't involve $x_k,\bar{x}_k$.
If possible, find $k$ such that 
\[
\min(\sigma(P_{k,0}),\sigma(P_{k,1})) < \sigma(P_{k,*}),
\]
otherwise choose $k$ arbitrarily.

We have the following identities:
\begin{align*}
P &= P_{k,*} (1 - x_k - \bar{x}_k) + \bar{x}_k (P_{k,0} + P_{k,*}) + x_k (P_{k,1} + P_{k,*}) \\ &=
P_{k,0} (x_k + \bar{x}_k - 1) + (P_{k,*} + P_{k,0}) + x_k (P_{k,1} - P_{k,0}) \\ &=
P_{k,1} (x_k + \bar{x}_k - 1) + (P_{k,*} + P_{k,1}) + \bar{x}_k(P_{k,0} - P_{k,1}).
\end{align*}

We choose the pivot (appearing in the first term) to be whichever of $P_{k,*},P_{k,0},P_{k,1}$ has minimal sparsity, and apply the inductive construction to the remaining two terms (after dropping the factors $x_k,\bar{x}_k$). To see that both of these polynomials vanish on every valid assignment (not involving $x_k,\bar{x}_k$), substitute $(x_k,\bar{x}_k) = (0,1)$ and $(1,0)$ into $P = P_{k,*} + \bar{x}_k P_{k,0} + x_k P_{k,1}$: this gives $P_{k,*} + P_{k,0} = 0$ and $P_{k,*} + P_{k,1} = 0$ on valid assignments, and subtracting them yields $P_{k,1} - P_{k,0} = 0$ as well.

An easy induction shows that each coefficient of $Q_k$ is a signed sum of coefficients of different monomials in $P$, implying that these coefficients are bounded in magnitude by the sum of magnitudes of coefficients in $P$.

In order to bound the sparsity, denote by $a\le b\le c$ the sparsities of $P_{k,*},P_{k,0},P_{k,1}$ arranged in nondecreasing order. The sparsity of $Q_k$ is thus $a$, and the inductive construction is applied to polynomials whose sparsities are at most $a+b$ and $a+c$. Therefore it suffices to prove the inequality
\[
 a + [(a+b)^\alpha - (a+b)] + [(a+c)^\alpha - (a+c)] \le (a+b+c)^\alpha - (a+b+c),
\]
or equivalently,
\[
 (a+b)^\alpha + (a+c)^\alpha \le (a+b+c)^\alpha.
\]
Calculation shows that if we decrease $b$ or $c$ then the quantity $\mathrm{RHS}-\mathrm{LHS}$ decreases. Hence it suffices to prove this inequality when $a=b=c$. Canceling out a factor of $a^\alpha$, we need $2 \cdot 2^\alpha \le 3^\alpha$, which holds with equality for $\alpha = \log_{3/2} 2$.

In order to bound the degree, we consider two cases, according to whether the pivot is $P_{k,*}$ or not.

Suppose first that the pivot is not $P_{k,*}$, say it is $P_{k,0}$. Note that $P_{k,0}$ and $P_{k,1} - P_{k,0}$ have degree at most $d-1$, while $P_{k,*} + P_{k,0}$ has degree at most $d$. Applying the inductive construction yields polynomials $Q'_{\ell}$ (for $P_{k,*} + P_{k,0}$) of degree at most $\beta d$ and $Q''_{\ell}$ (for $P_{k,1} - P_{k,0}$) of degree at most $\beta (d-1)$. After multiplying the latter by $x_k$, their degrees are at most $\beta (d-1) + 1 \le \beta d$, which completes this case.

If the pivot is $P_{k,*}$ then for each $k$, at least $2/3$ of the monomials in the support of $P$ involve $x_k$ or $\bar{x}_k$. Thus the average monomial has degree at least $(2/3) n$, and consequently $d \ge (2/3) n$. Since the decomposition we obtain is succinct, it has degree at most $n$, completing the proof with $\beta = 3/2$.
\end{proof}

\begin{corollary} \label{cor:Hitting-puNSR}
If a CNF has a \hit{} refutation of size $s$ and width $W$ then it has an NSR refutation of sparsity $\poly(s)$ and degree $O(W)$. Furthermore, each coefficient has magnitude at most $s+1$, and the coefficients of $P_j$ are nonnegative integers.
\end{corollary}
\begin{proof}
Apply the \namecref{lem:filling} to $P := 1 - \sum_{i=1}^s \hat\chi_{D_i}$ to obtain polynomials $Q_1,\dots,Q_n$. We thus have
\[
 1 = \sum_{j=1}^m \left(\sum_{i\colon j(i)=j} \hat\chi_{D_i\setminus C_j}\right) \hat\chi_{C_j} + \sum_{k=1}^n Q_k (x_k + \bar{x}_k - 1). \qedhere
\]
\end{proof}

In particular, we obtain a polynomial simulation of \hit{} by the fragment of unary NSR in which all coefficients of $P_j$ are nonnegative integers. We call this system \emph{positive unary NSR}, or puNSR for short.

\begin{theorem} \label{thm:Hitting-puNSR}
The proof systems \hit{} and puNSR are polynomially equivalent, with transformations that preserve the width/degree up to a constant factor.
\end{theorem}
\begin{proof}
We already proved one direction in \Cref{cor:Hitting-puNSR}. For the other direction, consider a CNF $F=\{C_1,\dots,C_m\}$ and a puNSR refutation
\[
 1 = \sum_{j=1}^m P_j \hat\chi_{C_j} + \sum_{k=1}^n \bigl[ Q_k (x_k + \bar{x}_k - 1) + U_k(x_k^2-x_k) + V_k(\bar{x}_k^2-\bar{x}_k) \bigr].
\]

The polynomial $P_j \hat\chi_{C_j}$ is not necessarily succinct. However, we can make it succinct by removing or simplifying each monomial, obtaining a polynomial $P'_j$ such that $P'_j \hat\chi_{C_j}$ and $P_j \hat\chi_{C_j}$ agree on all valid assignments. This transformation can only reduce the size and degree of the refutation, and the coefficients of $P'_j$ are still nonnegative.

For any valid assignment we have
\[
 1 = \sum_{j=1}^m P'_j \hat\chi_{C_j},
\]
since all other terms vanish. Since all coefficients of $P'_j$ are nonnegative integers, each valid assignment must be covered by exactly one $P'_j \hat\chi_{C_j}$, and by exactly one monomial of $P'_j$. Thus this is essentially a \hit{} proof whose size is at most the size of the original puNSR refutation, and whose width is at most its degree.
\end{proof}

\Cref{thm:Hitting-puNSR} establishes a stronger, ``degree-aware'' notion of polynomial equivalence---which we call \emph{strong polynomial equivalence} below---meaning that size grows polynomially while width and degree are linearly related. This is particularly useful for applications to TFNP, where the standard complexity measure is $\log \text{size} + \text{degree}$. Note that under this mixed measure, dual variables can always be eliminated at the cost of a multiplicative factor of $2^{\text{degree}}$.

The same machinery extends to the weighted variants with virtually no changes, since in each variant the identity $1=\sum_i w_i\hat\chi_{D_i}$ must hold for every valid assignment over the ring of weights. For these variants we return to the measure of \Cref{sec:prelim}: a refutation $\pi=(w_i,D_i)_{i\le s}$ is measured by $\size(\pi)$, and a \modhit{p} refutation by its number of terms~$s$.

\begin{theorem}\label{thm:variants-nsr}
The following pairs of proof systems are strongly polynomially equivalent:
\begin{enumerate}[(a)]
\item \modhit{p} and $\F_p$-NSR, for every prime $p$. In particular, \oddhit{} and $\F_2$-NSR.
\item \signedhit{} and unary NSR.
\item \weightedhit{} and NSR (over $\Z$, with coefficients written in binary).
\item \frachit{} and $\Q$-NSR in which the coefficients of each $P_j$ are nonnegative.
\item \signedfrachit{} and $\Q$-NSR.
\end{enumerate}
\end{theorem}
\begin{proof}
We follow the proof of \Cref{thm:Hitting-puNSR}. Let $R$ be the ring of weights: $\F_p$, $\Z$ or $\Q$.

\emph{From a variant to NSR.} Take a refutation $\pi=(w_i,D_i)_{i\le s}$ of width $W$, where each $D_i$ is a weakening of $C_{j(i)}$. Define $P:=1-\sum_i w_i\hat\chi_{D_i}$ as a polynomial over $x_k,\bar x_k$ with coefficients in $R$. Then $P$ is succinct, has degree at most $W$ and sparsity at most $s+1$, and vanishes on every valid assignment. Because the proof of \Cref{lem:filling} uses only additions and subtractions of coefficients, it works over any of these rings $R$ and produces polynomials $Q_1,\dots,Q_n$ satisfying $P=\sum_kQ_k(x_k+\bar x_k-1)$, with total sparsity $\poly(s)$ and degree $O(W)$. Each coefficient of $Q_k$ is a signed sum of coefficients of $P$. So
\[
 1=\sum_{j=1}^m\Bigl(\sum_{i\colon j(i)=j}w_i\hat\chi_{D_i\setminus C_j}\Bigr)\hat\chi_{C_j}+\sum_{k=1}^nQ_k(x_k+\bar x_k-1).
\]
This is an NSR refutation of degree $O(W)$ over $R$. Let us verify the size in each case:
\begin{itemize}
\item \modhit{p}: the coefficients lie in $\F_p$.
\item \signedhit: the coefficients of $P$ have absolute values summing to at most $s+1$, so every coefficient of $Q_k$ and of $P_j$ is an integer of absolute value at most $s+1$, giving unary size $\poly(s)$.
\item \weightedhit, \frachit{} and \signedfrachit: a signed sum of at most $s+1$ coefficients has bit size $\poly(\size(\pi))$.
\item \frachit: in addition, the coefficients of $P_j$ are sums of weights $w_i\ge0$, so they are nonnegative.
\end{itemize}

\emph{From NSR to a variant.} Take an NSR refutation over $R$ of degree $d$:
\[
 1 = \sum_{j=1}^m P_j \hat\chi_{C_j} + \sum_{k=1}^n \bigl[Q_k (x_k + \bar{x}_k - 1) + U_k(x_k^2-x_k) + V_k(\bar{x}_k^2-\bar{x}_k) \bigr].
\]
On any valid assignment, the second sum vanishes, leaving $1=\sum_jP_j\hat\chi_{C_j}$. Consider each monomial $c\cdot\mu$ of $P_j$. If $\mu\hat\chi_{C_j}$ contains both $x_k$ and $\bar x_k$ for some $k$, it vanishes on all valid assignments and can be dropped. Otherwise, replacing every power $x_k^r$ or $\bar x_k^r$ by its first power yields the monomial $\hat\chi_D$ of a clause $D$ weakening $C_j$ that agrees with $\mu\hat\chi_{C_j}$ on valid assignments. Thus $\sum c\cdot \chi_D=1$ holds on $\{0,1\}^n$. Merging identical pairs $(j,D)$ and dropping zero-weight terms yields a refutation of width at most $d$ whose number of terms is at most the total number of monomials in the polynomials $P_j$.
\begin{itemize}
\item \modhit{p}, \weightedhit, \frachit{} and \signedfrachit: the weights lie in $R$, and their bit sizes do not grow beyond a sum of input coefficients.
\item \frachit: in addition, the coefficients of $P_j$ are nonnegative, so the weights are nonnegative.
\item \signedhit: the weights are integers. Replace a term $(c,D)$ by $|c|$ copies of $(\pm1,D)$. The number of terms is at most the unary size of the NSR refutation.
\end{itemize}
In every case the size grows polynomially, and the width/degree changes by at most a constant factor.
\end{proof}

\section{The map of simulations}
\label{sec:map}

In this section we state the diagram of \Cref{fig:map} as a theorem and explain which results it follows from.

\begin{theorem}\label{thm:map}
The diagram in \Cref{fig:map} is correct. The strictness of the simulation of \signedhit{} by \weightedhit{} is due to~\cite{SignedWeighted}. In particular:
\begin{enumerate}[(a)]
\item The following simulations are strict:
\begin{gather*}
\hit<_p \signedhit<_p \weightedhit<_p \signedfrachit,\\
\hit<_p \frachit<_p \signedfrachit.
\end{gather*}
\item \frachit{} and \signedhit{} are incomparable. So are \frachit{} and \weightedhit.
\end{enumerate}
\end{theorem}

\begin{proof}
We prove the upper and lower bounds in later sections.
\begin{itemize}
\item \signedfrachit{} versus \weightedhit{} (\Cref{cor:sfh}). The formulas $\PMx_p$ have short \signedfrachit{}
  refutations by \Cref{thm:phiupper}. Every \weightedhit{} refutation of $\PMx_p$ is exponential by
  \Cref{thm:philower}.
\item \frachit{} versus \weightedhit{} (\Cref{cor:fh}). The formulas $\PMx_p$ have short \frachit{} refutations by
  \Cref{cor:phifh}. The lower bound is again \Cref{thm:philower}.
\item \signedhit{} versus \frachit{} (\Cref{cor:fhsh}). Let $G_n=K_{40n+1,40n+3}$. The formulas $\PM_{G_n}$ have short \signedhit{} refutations by \Cref{thm:pmsigned} with $a=40n+1$. Every \frachit{} refutation of $\PM_{G_n}$ is
  exponential by \Cref{thm:fhlower}.
\end{itemize}
Since every \signedhit{} refutation is also a \weightedhit{} and a \signedfrachit{} refutation of the same size, and every \hit{} refutation is both a \signedhit{} and a \frachit{} refutation, each separation from \weightedhit{} is also a separation from \signedhit{} and from \hit, and each separation from \frachit{} is also a separation from \hit. In particular, \Cref{cor:fhsh} gives $\hit<_p \signedhit$ and $\frachit<_p \signedfrachit$, and \Cref{cor:fh} gives $\hit<_p \frachit$. Moreover, because each upper bound is polynomial in the number of variables and each lower bound counts terms, all of these separations are robust by \Cref{rem:robust}.
\end{proof}

\paragraph{\signedhit{} versus \weightedhit.} The simulation of \signedhit{} by \weightedhit{} is also strict: \signedhit{} does not polynomially simulate \weightedhit{} (this is due to~\cite{SignedWeighted}). By \Cref{thm:variants-nsr}, it follows that unary NSR does not polynomially simulate (binary) NSR.

\paragraph{\modhit{p}.} Reducing the weights modulo $p$ turns a \weightedhit{} refutation into a \modhit{p} refutation (\Cref{lem:modp}). So
\[
 \hit <_p \signedhit <_p \weightedhit <_p \modhit{p},
\]
and the systems \modhit{p} for different primes~$p$ are pairwise incomparable (\Cref{sec:modp}). Here, a simulation by \modhit{p} is measured in the number of terms.

\paragraph{Simulations by stronger systems.} 
Filmus et al.~\cite{HittingFull} showed that Extended Frege polynomially simulates \hit. Uezato and Sonoda~\cite{UezatoSonoda} improved this to a much weaker system, bounded-depth threshold Frege:

\begin{theorem}[{\cite[Theorem~2.1]{UezatoSonoda}}]\label{thm:tc0}
A deterministic algorithm converts an explicit \hit{} refutation of a CNF $F$ into a PTK refutation of $F$. The output has depth at most an absolute constant $D$, and the running time is polynomial in the combined size of $F$ and the supplied refutation.
\end{theorem}

Here PTK is the bounded-depth threshold Frege (TC$^0$-Frege) calculus of Buss and Clote. As Uezato and Sonoda remark, the same argument allows explicit binary-encoded integer weights, provided the weighted sum is identically a nonzero constant and every subcube falsifies a specified input clause. Consequently, TC$^0$-Frege also polynomially simulates \signedhit{} and \weightedhit, whereas we do not know whether it simulates \frachit{} or \signedfrachit.

\section{\signedfrachit{} versus \weightedhit}
\label{sec:sfh}

In this section we separate \signedfrachit{} from \weightedhit{} on the formulas $\PMx_p$ of \Cref{def:phi}. The upper bound divides the counting identity of \Cref{lem:count} by $p$. The lower bound reduces integer weights modulo $p$ and uses a degree lower bound over $\F_p$.

\subsection{The upper bound}

\begin{theorem}\label{thm:phiupper}
For every prime $p$, $\PMx_p$ has a \signedfrachit{} refutation with fewer than $160p^2$ terms. Each term has width at most $6$ and weight in $\{\pm1/p,\pm2/p\}$. Its size is $O(p^2\log p)=O(n_p\log n_p)$.
\end{theorem}

\begin{proof}
Let $G=K_{p-1,2p-1}$, so $|R|-|L|=p$. By \Cref{lem:local}, each $A_v$ is a sum of $1+2+5(\Delta_v-1)$ terms $c\cdot \chi_D$, where $c\in\{\pm1,-2\}$ and $D$ is a weakening of a clause of $\PMpre(G)$ of width at most~$3$. By \Cref{lem:count} with $k=p$, these terms form a \signedfrachit{} refutation of $\PMpre(G)$ with weights in $\{\pm1/p,\pm2/p\}$. Now apply \Cref{lem:lift}. A term of width $w\le3$ becomes $2^w\le8$ terms, and the width doubles to at most~$6$. At a vertex $v$, the term $1-s_{v,\Delta_v}$ has width~$1$, the two terms of $g_1$ have width~$2$, and the five terms of each $g_i$ with $i\ge2$ have width~$3$. So vertex $v$ gives $2+2\cdot4+5(\Delta_v-1)\cdot8<40\Delta_v$ terms. In total there are fewer than $40\sum_v\Delta_v=80|E|<160p^2$ terms. Each weight has $O(\log p)$ bits and $p^2\le n_p\le12p^2$, so the size is $O(p^2\log p)=O(n_p\log n_p)$.
\end{proof}

\subsection{The lower bound}

\begin{theorem}\label{thm:philower}
For every prime $p$, every \modhit{p} refutation of $\PMx_p$ has at least $(4/3)^p$ terms. Hence every \weightedhit{} refutation of $\PMx_p$ has at least $(4/3)^p=2^{\Omega(\sqrt{n_p})}$ terms.
\end{theorem}
This covers every \signedhit{} and \hit{} refutation. The proof is a chain of four lemmas. The linear encoding $\PMlin(G)$ needs high NS degree over $\F_p$ (\Cref{lem:design}). Hence so does the prefix encoding $\PMpre(G)$ (\Cref{lem:transfer}). XOR lifting turns high degree into many terms (\Cref{lem:degtosize}). Finally, integer weights can be reduced modulo $p$ (\Cref{lem:modp}).

The first step is a lower bound on the NS degree of the linear encoding. It holds for complete bipartite graphs whose two sides both have size $-1$ modulo $p$. The sides may have different sizes. Then the graph has no perfect matching, but over $\F_p$ no NS refutation of degree below $p$ sees this.

\begin{lemma}\label{lem:design}
Let $p$ be a prime and let $a,b\ge1$ with $a\equiv b\equiv-1\pmod p$. Then $\PMlin(K_{a,b})$ has no NS refutation of degree $p-1$ over $\F_p$.
\end{lemma}
The intuition is as follows. By~\ref{it:design}, it is enough to find a functional that looks like the expectation over a random perfect matching. Let $c_k$ be its value on a matching of size $k$. A matching of size $k$ that misses a left vertex can be extended at this vertex in $b-k$ ways, so we need $c_k=(b-k)c_{k+1}$. At a right vertex there are $a-k$ ways, so we need $c_k=(a-k)c_{k+1}$. If $a=b$, both conditions hold for the uniform distribution on perfect matchings, where $c_k=1/(a(a-1)\cdots(a-k+1))$. If $a\ne b$, the two conditions contradict each other over $\Q$. Over $\F_p$ they coincide, since $a\equiv b\pmod p$.

\begin{proof}
Let $d=p-1$. For $0\le k\le d-1$ we have $a-k\equiv-(k+1)\not\equiv0\pmod p$. So we may set $c_0=1$ and $c_{k+1}=c_k/(a-k)\in\F_p$ for $0\le k\le d-1$. Define a
linear functional on multilinear polynomials of degree at most $d$ by
\[
  \cE(x_S)=c_{|S|}\ \text{ if $S$ is a matching},\qquad \cE(x_S)=0\ \text{ otherwise}.
\]
We check the conditions of~\ref{it:design}. First, $\cE(1)=c_0=1$.

\emph{Collision axioms.} Let $e\ne e'$ share a vertex and $|S|\le d-2$. Then $\ML(x_Sx_ex_{e'})=x_{S\cup\{e,e'\}}$, so $\cE$ evaluates to $0$ because $S\cup\{e,e'\}$ is not a matching.

\emph{Vertex axioms.} Let $|S|=k\le d-1$. Then $\ML(x_S\ell_v)=\sum_{e\in E(v)}x_{S\cup\{e\}}-x_S$. There are three
cases.
\begin{itemize}
\item $S$ is not a matching. Then no $S\cup\{e\}$ is a matching, and the value is $0$.
\item $S$ is a matching that covers $v$ by an edge $e_0$. Then $S\cup\{e_0\}=S$, and $S\cup\{e\}$ is not a matching for
the other $e\in E(v)$, so the value is $c_k-c_k=0$.
\item $S$ is a matching that does not cover $v$. Then $S\cup\{e\}$ is a matching exactly when the other endpoint of $e$ is
not covered by $S$. If $v\in L$, there are $b-k$ such edges, whereas if $v\in R$, there are $a-k$. The value is therefore $(b-k)c_{k+1}-c_k$ or $(a-k)c_{k+1}-c_k$, both of which vanish since $b-k=a-k$ in $\F_p$ and $(a-k)c_{k+1}=c_k$.
\end{itemize}
By~\ref{it:design}, there is no NS refutation of degree $d=p-1$.
\end{proof}

The formula $\PMx_p$ is built from the prefix encoding $\PMpre(G)$, not from the linear one. The next lemma moves the degree lower bound to the prefix encoding. It shows that an NS refutation of $\PMpre(G)$ gives an NS refutation of $\PMlin(G)$ of the same degree.

\begin{lemma}\label{lem:transfer}
Let $G$ be a bipartite graph with any orders of the sets $E(v)$, and let $\F$ be a field. If $\PMpre(G)$ has an NS refutation of degree $d$ over $\F$, then so does $\PMlin(G)$.
\end{lemma}
\begin{proof}
Let $\sigma$ be the substitution that keeps every $x_e$ and replaces every $s_{v,i}$ by the prefix sum
$S_{v,i}=x_{e_{v,1}}+\dots+x_{e_{v,i}}$. It does not increase degrees, since it maps each
variable to a linear polynomial.

Fix a vertex $v$. Call an assignment to the edge variables at $v$ \emph{light} if at most one of them equals $1$. On a
light assignment, $S_{v,i}$ is $0$ or $1$ and equals the OR of $x_{e_{v,1}},\dots,x_{e_{v,i}}$. This is exactly the
intended meaning of $s_{v,i}$. So the prefix encoding and the linear one agree on light assignments.

We show that only light assignments matter. Let $g$ be a polynomial in the edge variables at $v$ that vanishes on every light assignment. We want to show that $g$ is
$(\deg g)$-derivable from $\PMlin(G)$.
Write $\ML(g)=\sum_Tc_Tx_T$. The value at the all-zero assignment is $c_\emptyset$, so $c_\emptyset=0$. The value at
the assignment with a single $1$ at $e$ is $c_\emptyset+c_{\{e\}}$, so $c_{\{e\}}=0$. Hence every monomial $x_T$ of
$\ML(g)$ has $|T|\ge2$. Pick $e\ne e'$ in $T$. Then $x_T=x_{T\setminus\{e,e'\}}\cdot x_ex_{e'}$, where $x_ex_{e'}$ is
a collision axiom (both edges contain $v$) and $|T|\le\deg g$. Since $g\equiv\ML(g)\pmod B$, $g$ is
$(\deg g)$-derivable.

We show that $\sigma$ maps every axiom $a$ of $\PMpre(G)$, and every Boolean axiom, to a polynomial that is
($\deg a$)-derivable from $\PMlin(G)$.
\begin{itemize}
\item Clauses \ref{it:P1}--\ref{it:P3} at $v$. Let $g=\sigma(\chi_C)$. It depends only on the edge variables at $v$, and
$\deg g\le|C|$. On a light assignment $x$, let $S(x)$ set each $s_{v,i}$ to $S_{v,i}(x)$. The assignment $(x,S(x))$ is Boolean and satisfies \ref{it:P1}--\ref{it:P3} at $v$. So
$g(x)=\chi_C(x,S(x))=0$, and by the argument on light assignments above $g$ is $(\deg g)$-derivable.
\item Clause \ref{it:P4} at $v$. Here $\sigma(\chi_C)=1-S_{v,\Delta_v}=-\ell_v$.
\item Boolean axioms. $\sigma(x_e^2-x_e)=x_e^2-x_e$ lies in $B$. The polynomial $\sigma(s_{v,i}^2-s_{v,i})=S_{v,i}^2-S_{v,i}$
has degree $2$ and vanishes on light assignments, since $S_{v,i}\in\{0,1\}$ there. By the same argument, it is 2-derivable.
\end{itemize}

Now suppose that $1$ is $d$-derivable from $\PMpre(G)$, that is $1\equiv h\pmod B$ for $h=\sum_Cq_C\chi_C$ with
$\deg q_C+|C|\le d$. Then $\deg h\le d$ and $\ML(h)=1$, so
\[
  1=\sum_Cq_C\cdot \chi_C+\sum_tr_t\cdot (t^2-t)\qquad\text{with }\deg r_t\le d-2,
\]
where $t$ runs over all variables $x_e$ and $s_{v,i}$. Apply $\sigma$. Since $\sigma$ is a ring homomorphism, $\sigma(q_C\chi_C)=\sigma(q_C)\cdot \sigma(\chi_C)$ with $\deg\sigma(q_C)\le d-|C|$, and $\sigma(r_t(t^2-t))=\sigma(r_t)\cdot \sigma(t^2-t)$ with $\deg\sigma(r_t)\le d-2$. By the list above and~\ref{it:closure}, every
term on the right becomes $d$-derivable from $\PMlin(G)$. So $1$ is $d$-derivable from $\PMlin(G)$.
\end{proof}

The third step turns high degree into many terms. This is why $\PMx_p$ is a lifted formula: XOR lifting converts a degree lower bound for $F$ into a lower bound on the number of terms for $F\circ\oplus$.

\begin{lemma}[{\cite[Lemma~5.3]{HittingFull}}]\label{lem:degtosize}
Let $F$ be a CNF, $\F$ a field and $d\ge1$. If $F$ has no NS refutation of degree $d-1$ over $\F$, then every $\F$-weighted hitting refutation of $F\circ\oplus$ has at least $(4/3)^d$ terms.
\end{lemma}
We do not repeat the proof here, see~\cite{HittingFull}. 

\Cref{lem:degtosize} speaks about weights from a field. To apply it to \weightedhit, we pass from rational weights to $\F_p$. This works whenever no weight has $p$ in its denominator.

\begin{lemma}\label{lem:modp}
Let $p$ be a prime, and let $(w_i,D_i)_{i\le s}$ be a \signedfrachit{} refutation of $F$ in which every weight has a denominator coprime to $p$. This includes every \weightedhit{} refutation. Reducing each weight modulo $p$ and deleting the terms whose weight becomes $0$ yields a \modhit{p} refutation of $F$ with at most $s$ terms.
\end{lemma}
\begin{proof}
The rationals with denominator coprime to $p$ form a ring, and reduction modulo $p$ is a ring homomorphism from this ring to $\F_p$. So the identity $\sum_iw_i\chi_{D_i}(\alpha)=1$ still holds in $\F_p$, and the deleted terms contribute $0$.
\end{proof}

This reduction fails for weights with denominator $p$. Our separation uses exactly this.

\begin{proof}[Proof of \Cref{thm:philower}]
Let $G=K_{p-1,2p-1}$, so that $p-1\equiv2p-1\equiv-1\pmod p$. By \Cref{lem:design}, $\PMlin(G)$ has no NS refutation of degree $p-1$ over $\F_p$, and by \Cref{lem:transfer} neither has $\PMpre(G)$. Applying \Cref{lem:degtosize} with $d=p$ shows that every \modhit{p} refutation of $\PMx_p$ has at least $(4/3)^p$ terms, and by \Cref{lem:modp} the same holds for every \weightedhit{} refutation. Finally, $n_p\le12p^2$.
\end{proof}

\subsection{The separation}

\begin{corollary}\label{cor:sfh}
\weightedhit{} does not polynomially simulate \signedfrachit, and neither does \signedhit. Precisely, the formulas $\PMx_p$ admit \signedfrachit{} refutations of size $O(n_p\log n_p)$, whereas every \weightedhit{} refutation of $\PMx_p$ has $2^{\Omega(\sqrt{n_p})}$ terms.
\end{corollary}
\begin{proof}
Combine \Cref{thm:phiupper,thm:philower}.
\end{proof}

\section{\frachit{} versus \weightedhit}
\label{sec:fh}

The refutation of \Cref{thm:phiupper} uses negative weights: the two sides of the graph are counted with opposite signs, and the local identities of \Cref{lem:local} have negative coefficients. Here we construct refutations with nonnegative weights. They still have polynomial size, at the cost of logarithmic width.

\begin{theorem}\label{thm:pm}
Let $1\le a<b$ be integers with $b\ge2a-1$. Put $d=b-a$. For any orders of the edges, $\PMpre(K_{a,b})$ has a \frachit{} refutation with at most $2^{18}a^4b^4$ terms of width at most $10+3\lc{a}+3\lc{b}$. Its weights lie in $\{1/(da),(d+1-a)/(da)\}$, and it can be computed in time polynomial in $a$ and $b$.
\end{theorem}
The high-level idea is that each vertex uses binary search on its prefix variables to select an incident edge. If $N$ denotes the number of edges selected by both endpoints, then $a-N$ and $b-N$ count the remaining vertices on the left and right sides, respectively. A fixed quadratic polynomial in these counts evaluates identically to~$1$ and expands into a nonnegative combination of bad events.

\subsection{Proof of Theorem~\ref{thm:pm}}

Let $|L|=a$ and $|R|=b$.  Put
$s_{v,0}:=0$.

\paragraph{Bad patterns.} Each of the following partial assignments at $v$ extends the falsifying assignment of one of the clauses \ref{it:P1}--\ref{it:P4} of $\PMpre(K_{a,b})$ at $v$. The clause is shown on the right.
\begin{itemize}
\item[(V1)]\phantomsection\clauselabel{V1}{it:V1} $s_{v,\Delta_v}=0$ \hfill $s_{v,\Delta_v}$
\item[(V2)]\phantomsection\clauselabel{V2}{it:V2} $s_{v,i-1}=0$, $x_{e_{v,i}}=0$, $s_{v,i}=1$, for $1\le i\le \Delta_v$ \hfill
$\bar s_{v,i}\lor s_{v,i-1}\lor x_{e_{v,i}}$, or $\bar s_{v,1}\lor x_{e_{v,1}}$ if $i=1$
\item[(V3)]\phantomsection\clauselabel{V3}{it:V3} $x_{e_{v,i}}=1$, $s_{v,i}=0$, for $1\le i\le \Delta_v$ \hfill $\bar x_{e_{v,i}}\lor s_{v,i}$
\item[(V4)]\phantomsection\clauselabel{V4}{it:V4} $s_{v,i-1}=1$, $x_{e_{v,i}}=1$, for $2\le i\le \Delta_v$ \hfill $\bar s_{v,i-1}\lor\bar x_{e_{v,i}}$
\item[(V5)]\phantomsection\clauselabel{V5}{it:V5} $s_{v,k-1}=1$, $s_{v,k}=0$, for $2\le k\le \Delta_v$ \hfill $\bar s_{v,k-1}\lor s_{v,k}$
\end{itemize}

\paragraph{Binary search.} Fix a vertex $v$ and an assignment $y$. We use two searches on the prefix variables at $v$.
\begin{itemize}
\item The \emph{up-search} at $v$ is used when $s_{v,\Delta_v}=1$. It keeps two indices $i_0<i_1$ with $s_{v,i_0}=0$ and $s_{v,i_1}=1$, starting from $i_0=0$ and $i_1=\Delta_v$. While $i_1-i_0>1$, it queries $s_{v,m}$ at the midpoint $m=\lfloor(i_0+i_1)/2\rfloor$ and replaces $i_0$ or $i_1$ by $m$. It makes at most $\lc{\Delta_v}$ queries. It ends at the index $i=i_1$, where $s_{v,i-1}=0$ and $s_{v,i}=1$.
\item The \emph{down-search} on $[i_0,i_1]$ is used when $i_0<i_1$, $s_{v,i_0}=1$ and $s_{v,i_1}=0$. It works in the same way with $0$ and $1$ exchanged. It makes at most $\lc{\Delta_v}$ queries. It ends at an index $k$ with $s_{v,k-1}=1$ and $s_{v,k}=0$. Here $k\ge2$, since $s_{v,i_0}=1$ forces $i_0\ge1$.
\end{itemize}

\paragraph{Selections.} The \emph{selection} $\sel_v(y)$ is the edge $e_{v,i}$ if $s_{v,\Delta_v}=1$, the up-search ends
at $i$, and $x_{e_{v,i}}=1$. Otherwise $\sel_v(y)$ is undefined. An edge $e$ with endpoints $u\in L$ and $r\in R$ is
\emph{mutually selected} if $\sel_u(y)=e=\sel_r(y)$. Let $g_v(y)=1$ if $\sel_v(y)$ is defined and mutually selected,
and $g_v(y)=0$ otherwise. Since each vertex selects at most one edge and every mutually selected edge has one endpoint on each side, we have
\begin{equation}\label{eq:mutual}
\sum_{u\in L}g_u(y)=\sum_{r\in R}g_r(y)=\text{the number of mutually selected edges at }y.
\end{equation}

\paragraph{Decision trees.} For a vertex $v$, let $\cT_v$ be the decision tree defined below, where any query already answered along the current path is skipped. 
\begin{enumerate}
\item Query $s_{v,\Delta_v}$. If it is $0$: bad leaf of type \ref{it:V1} at $v$.
\item Run the up-search at $v$, ending at some $i$. Query $x_{e_{v,i}}$. If it is $0$, output a bad leaf of type \ref{it:V2} at $v$.
\item Let $w$ be the other endpoint of $e_{v,i}$, and let $j$ be the position of $e_{v,i}$ in the edge order at $w$, that is $e_{v,i} = e_{w,j}$. Query $s_{w,\Delta_w}$. If it is $0$: bad leaf of type \ref{it:V1} at $w$. Otherwise run the up-search at $w$. If it ends at $j$: \emph{good leaf}.
\item Otherwise the up-search at $w$ ended at some $j'\ne j$. We know that $x_{e_{v,i}}=1$, but the up-search says that the prefix variables at $w$ first become $1$ at position $j'$, not at $j$. So these variables are wrong somewhere between $j$ and $j'$, and we look for the place. Query $s_{w,j}$. If it is $0$, output a bad leaf of type \ref{it:V3} at $w$. Otherwise, if $j\ge2$, query $s_{w,j-1}$. If it is $1$, output a bad leaf of type \ref{it:V4} at $w$. In the remaining case $s_{w,j-1}=0$ (for $j=1$ this is the constant $s_{w,0}$) and $s_{w,j}=1$, while the up-search gave $s_{w,j'-1}=0$ and $s_{w,j'}=1$. If $j<j'$, then $j\ne j'-1$, because $s_{w,j}=1$ and $s_{w,j'-1}=0$. So $j<j'-1$, and we run the down-search on $[j,j'-1]$. If $j>j'$, then $j'\ne j-1$, because $s_{w,j'}=1$ and $s_{w,j-1}=0$. So $j'<j-1$, and we run the down-search on $[j',j-1]$. In either case we reach a bad leaf of type \ref{it:V5} at $w$.
\end{enumerate}

For a vertex $v$, let $\bar\Delta_v$ be the common degree of its neighbours, that is, $\bar\Delta_v=a + b - \Delta_v$.
\begin{lemma}\label{lem:trees}
For every vertex $v$ and every assignment $y$:
\begin{enumerate}[(a)]
\item Assignment $y$ reaches exactly one leaf of $\cT_v$. This leaf is good exactly when $g_v(y)=1$.
\item Every bad leaf of $\cT_v$, as a partial assignment, extends the falsifying assignment of a clause of
$\PMpre(K_{a,b})$.
\item Every leaf of $\cT_v$ fixes at most $h_v=5+\lc{\Delta_v}+2\lc{\bar\Delta_v}$ variables.
\end{enumerate}
\end{lemma}

\begin{proof}
(a) $\cT_v$ is a decision tree. Steps 1--2 compute $\sel_v(y)$, and reach step~3 exactly when it is defined and equals
$e_{v,i}$. Then $x_{e_{v,i}}=1$ is known, so $\sel_w(y)=e_{v,i}$ holds exactly when $s_{w,\Delta_w}=1$ and the up-search at $w$ ends at $j$.
This is the good leaf of step~3. All other leaves are reached only when $g_v=0$.
(b) Each bad leaf is named after the pattern it contains. In step~2, the values $s_{v,i-1}=0$ and $s_{v,i}=1$ come from
the up-search (with $s_{v,0}=0$ a constant). In step~4, $x_{e_{v,i}}=1$ is known, and the other values come from the
up-search at $w$ and from the queries of step~4. Every down-search ends at a pattern \ref{it:V5}.
(c) Step~1 makes one query, step~2 at most $\lc{\Delta_v}+1$, step~3 at most $1+\lc{\bar\Delta_v}$, and step~4 at most
$2+\lc{\bar\Delta_v}$.
\end{proof}

\paragraph{The refutation.} Let $\cB_v$ and $\cG_v$ be the sets of bad and good leaves of $\cT_v$. For a leaf
$\lambda$, let $\chi_\lambda$ be the indicator of the assignments that extend it. By \Cref{lem:trees}(a),
$1-g_v=\sum_{\lambda\in\cB_v}\chi_\lambda$ and $g_v=\sum_{\mu\in\cG_v}\chi_\mu$. Let $N=\sum_{u\in L}g_u$, which equals
$\sum_{r\in R}g_r$ by~\eqref{eq:mutual}, be the number of mutually selected edges. Put $B_L=a-N$ and $B_R=b-N$. These are the numbers of vertices $v$ in $L$ and in $R$ with $g_v=0$.
Note that $B_L=\sum_{u\in L} (1-g_u)$ and $B_R=\sum_{r\in R} (1-g_r)$.
Recall that $d=b-a$. Then $B_R=d+B_L$ at every assignment, so
\[
B_RN+B_L(B_L-1)=(d+B_L)(a-B_L)+B_L^2-B_L=da-(d+1-a)B_L .
\]
Let $\alpha=1/(da)$ and $\gamma=(d+1-a)/(da)$. Dividing by $da$ gives, at every assignment,
\begin{equation}\label{eq:identity}
\alpha B_RN+\alpha B_L(B_L-1)+\gamma B_L=1 .
\end{equation}
Each $1-g_u$ takes values in $\{0,1\}$, so 
\[
    B_L(B_L-1)=\sum_{u\in L} (1-g_u)^2 + \sum_{u\neq u'\in L} (1-g_u)(1-g_{u'}) - \sum_{u\in L} (1-g_u) = \sum_{u\ne u'\in L}(1-g_u)(1-g_{u'}),
\]
where the sums over $u\ne u'$ run over ordered pairs.
A product
$\chi_\lambda\chi_\mu$ is the indicator of $\lambda\cup\mu$ if the two partial assignments agree on their common
variables, and $0$ otherwise. So~\eqref{eq:identity} reads
\[
\sum_{r\in R}\sum_{u\in L}\sum_{\substack{\lambda\in\cB_r\\ \mu\in\cG_u}}\alpha\cdot \chi_{\lambda\cup\mu}
+\sum_{\substack{u,u'\in L\\u\ne u'}}\sum_{\substack{\lambda\in\cB_u\\ \mu\in\cB_{u'}}}\alpha\cdot \chi_{\lambda\cup\mu}
+\sum_{u\in L}\sum_{\lambda\in\cB_u}\gamma\cdot \chi_\lambda=1,
\]
where the sums run only over pairs $\lambda,\mu$ that agree on their common variables. For the other pairs $\chi_\lambda\chi_\mu=0$. Every partial assignment here contains a bad leaf, so by \Cref{lem:trees}(b) it represents the falsifying assignment of a weakening of some clause of $\PMpre(K_{a,b})$. All weights are nonnegative if and only if $\gamma\ge0$, that is, $b\ge2a-1$ (for $b=2a-1$, the last sum has weight $0$ and is dropped), giving a \frachit{} refutation.

\emph{Width.} By \Cref{lem:trees}(c), left vertices have $h_L=5+\lc{b}+2\lc{a}$ and right vertices
$h_R=5+\lc{a}+2\lc{b}$. A term has at most $h_R+h_L=10+3\lc{a}+3\lc{b}$ literals, or at most $2h_L\le h_R+h_L$.

\emph{Number of terms.} A tree of depth $h$ has at most $2^h$ leaves, and $2^{\lc{x}}<2x$. So
$|\cB_u|+|\cG_u|<256a^2b$ for $u\in L$ and $|\cB_r|+|\cG_r|<256ab^2$ for $r\in R$. The three sums have fewer than
$(b\cdot256ab^2)(a\cdot256a^2b)+(a\cdot256a^2b)^2+a\cdot256a^2b\le2^{18}a^4b^4$ terms. The trees and the sums can be
built in time polynomial in their size. \qed

\subsection{The separation}

\begin{corollary}\label{cor:phifh}
For every prime $p$, $\PMx_p$ has a \frachit{} refutation with $p^{O(1)}$ terms of width $O(\log p)$. Its weights are $1/(p(p-1))$ and $2/(p(p-1))$, and it can be computed in time polynomial in $p$.
\end{corollary}
\begin{proof}
Take $a=p-1$ and $b=2p-1$. Then $d=p$ and $b=2a+1\ge2a-1$, so $\alpha=1/(p(p-1))$ and $\gamma=2/(p(p-1))$. \Cref{thm:pm} gives fewer than $2^{18}(p-1)^4(2p-1)^4<2^{22}p^8$ terms of width at most
$W=10+3\lc{(p-1)}+3\lc{(2p-1)}\le13+6\lc{p}$. \Cref{lem:lift} gives a refutation of $\PMx_p$ with at most $2^W$
times as many terms, of width at most $2W\le26+12\lc{p}$, with the same weights. Since $2^W\le2^{13}(2p)^6=2^{19}p^6$,
there are fewer than $2^{41}p^{14}$ terms. Each weight has $O(\log p)$ bits, so the size is $p^{O(1)}$.
\end{proof}

In contrast to the width~$6$ of the signed refutations of \Cref{thm:phiupper}, the width of the refutations in \Cref{cor:phifh} grows with $p$. \Cref{rem:logwidth} sketches why this growth is necessary.

\begin{remark}\label{rem:logwidth}
One can show that every \frachit{} refutation of $\PMx_p$ has width $\Omega(\log p)$. We only sketch the argument. A suitable restriction turns $\PMx_p$ into disjoint copies of the Tseitin formula of a path. For these copies, an averaging argument over $\log p$ scales gives a lower bound on the width of every refutation with nonnegative weights. We omit the details.
\end{remark}

\begin{corollary}\label{cor:fh}
\hit, \signedhit{} and \weightedhit{} do not polynomially simulate \frachit. Precisely, the formulas $\PMx_p$ have \frachit{} refutations of size polynomial in $n_p$. Every \weightedhit{} refutation of $\PMx_p$ has $2^{\Omega(\sqrt{n_p})}$ terms.
\end{corollary}
\begin{proof}
The upper bound is \Cref{cor:phifh}, since $n_p=\Theta(p^2)$. The lower bound is \Cref{thm:philower}. \hit{} and \signedhit{} refutations are \weightedhit{} refutations.
\end{proof}

\begin{remark}[The denominators]\label{rem:denom}
The common denominator $p(p-1)$ of the weights is divisible by $p$. This is unavoidable: by \Cref{lem:modp,thm:philower}, every \frachit{} refutation of $\PMx_p$ whose denominators are coprime to $p$ has at least $(4/3)^p$ terms.
\end{remark}

\section{\frachit{} versus \signedhit}
\label{sec:fhsh}

In this section we separate \signedhit{} from \frachit. We use the standard encoding $\PM_G$ of the perfect matching principle (\Cref{sec:formulas}). When the two sides of $G$ differ by $1$ or $2$, a counting identity gives a short \signedhit{} refutation. For \frachit{} we prove an exponential lower bound by a communication argument.

\subsection{Short \signedhit{} refutations}

\begin{proposition}\label{prop:php}
The bijective pigeonhole principle $\PM_{K_{n,n+1}}$ has a \signedhit{} refutation with $O(n^3)$ terms.
\end{proposition}
\begin{proof}
Here $|R|-|L|=1$. \Cref{lem:vertex} writes each $A_v$ as a signed sum of $1+\binom{\Delta_v}2$ indicators of weakenings of
clauses. By \Cref{lem:count} with $k=1$ this is a \signedhit{} refutation. It has
$(n+1)\bigl(1+\binom n2\bigr)+n\bigl(1+\binom{n+1}2\bigr)=O(n^3)$ terms.
\end{proof}

When the two sides differ by $2$, \Cref{lem:count} alone gives only weights $\pm1/2$. To obtain weights $\pm1$, we combine it with a quadratic identity.

\begin{theorem}\label{thm:pmsigned}
Let $a\ge1$ and $b=a+2$. Then $\PM_{K_{a,b}}$ has a \signedhit{} refutation with at most $4a^2b^4$ terms, each of width at most $2b$. It can be computed in time polynomial in $a$.
\end{theorem}
\begin{proof}
Let $y=\sum_{u\in L}A_u$. By \Cref{lem:count}, $\sum_{r\in R}A_r=y+2$ at every assignment. Write $\binom t2=t(t-1)/2$
for any number $t$. Since $\binom{y+2}2-\binom y2=2y+1$, we have
\begin{equation}\label{eq:binom}
(y+2)+y-\binom{y+2}2+\binom y2=1 .
\end{equation}
Now we expand the binomials. For any numbers $t_1,\dots,t_m$,
\[
\binom{t_1+\dots+t_m}2=\sum_{i<j}t_it_j+\sum_i\binom{t_i}2 .
\]
If $k$ edges at $v$ have $z_e=1$, then $A_v=1-k$ and $\binom{A_v}2=\binom k2=\mathrm{AMO2}_v$. So, at every
assignment,~\eqref{eq:binom} becomes
\begin{equation}\label{eq:signed}
1=\sum_{r\in R}A_r+\sum_{u\in L}A_u-\sum_{\{r,r'\}\subseteq R}A_rA_{r'}+\sum_{\{u,u'\}\subseteq L}A_uA_{u'}
-\sum_{r\in R}\mathrm{AMO2}_r+\sum_{u\in L}\mathrm{AMO2}_u.
\end{equation}
Now expand each $A_v$ and each $\mathrm{AMO2}_v$ using \Cref{lem:vertex}. In a product $A_vA_{v'}$ the vertices $v\ne v'$ lie on the same side, so their edge sets are disjoint. Hence a term at $v$ and a term at $v'$ are consistent partial assignments. Their union extends the falsifying assignment of the clause of the first term, and its indicator is the product of the two indicators. So~\eqref{eq:signed} becomes a list of terms with weights $\pm1$ whose indicators sum to~$1$. This is a \signedhit{} refutation. Its number of terms is
\[
b\Bigl(1+\binom a2\Bigr)+a\Bigl(1+\binom b2\Bigr)+\binom b2\Bigl(1+\binom a2\Bigr)^2+\binom a2\Bigl(1+\binom b2\Bigr)^2
+b\binom a2+a\binom b2 .
\]
With $1+\binom x2\le x^2$, $\binom x2\le x^2/2$ and $a<b$, this is at most $4a^2b^4$. A term at one vertex fixes at most
$b$ variables, so a product fixes at most $2b$.
\end{proof}

\subsection{A lower bound for \frachit}

The lower bound uses communication complexity. Substituting $z_e=x_e\oplus y_e$ turns a \frachit{} refutation of $\PM_G$ into a cover of the cube by affine subspaces, with positive weights that sum to exactly~$1$ at every point. Such a cover with $s$ subspaces gives a partition bound of $O(s^2)$ for the search problem (\Cref{lem:prt}). But the partition bound of this search problem is exponential (\Cref{thm:search-disj,thm:disj}).

We use the partition bound of Jain and Klauck~\cite{JK10}, as defined in~\cite[Section~6.2]{HittingFull}. Let $S\subseteq\mathcal X\times\mathcal Y\times O$ be a relation. A \emph{rectangle} is a set $\Gamma=A\times B$ with $A\subseteq\mathcal X$ and $B\subseteq\mathcal Y$. Let $\mathrm{supp}(S)$ be the set of pairs $(x,y)$ such that $(x,y,o)\in S$ for some $o$. For $\varepsilon\in(0,1)$, $\prt_\varepsilon(S)$ is the minimum of $\sum_{o,\Gamma}w_{o,\Gamma}$, where there is one weight $w_{o,\Gamma}\ge0$ for every $o\in O$ and every rectangle $\Gamma\subseteq\mathcal X\times\mathcal Y$, subject to the following conditions. Here $\sum_{\Gamma\ni(x,y)}$ runs over all rectangles that contain $(x,y)$.
\begin{itemize}
\item for every $(x,y)\in\mathcal X\times\mathcal Y$: $\sum_o\sum_{\Gamma\ni(x,y)}w_{o,\Gamma}=1$;
\item for every $(x,y)\in\mathrm{supp}(S)$: $\sum_{o:(x,y,o)\in S}\ \sum_{\Gamma\ni(x,y)}w_{o,\Gamma}\ge1-\varepsilon$.
\end{itemize}

A \emph{linear clause} is a disjunction of linear equations over $\F_2$. Its \emph{falsifying set}, the set of assignments that falsify it, is an affine subspace. Let $\mathcal F=\{C_1,\dots,C_m\}$ be a set of linear clauses over variables $X\sqcup Y$, and define its \emph{clause-search relation} to be $S_{\mathcal F}=\{(x,y,i):C_i(x,y)=0\}$.

\begin{definition}\label{def:efc}
Let $\mathcal F$ be a set of linear clauses over $X\sqcup Y$. An \emph{exact fractional cover} for $\mathcal F$ is a family $(c_j,A_j)_{j\le s}$ such that:
\begin{itemize}
\item each $A_j$ is a nonempty affine subspace of $\{0,1\}^{X\sqcup Y}$ on which some clause of $\mathcal F$ is false;
\item each $c_j>0$;
\item $\sum_jc_j1_{A_j}=1$ on $\{0,1\}^{X\sqcup Y}$.
\end{itemize}
\end{definition}

The following lemma gives an upper bound on the partition bound in terms of the size of an exact fractional cover. It generalizes~\cite[Lemma~6.6]{HittingFull}, where all weights are~$1$.
\begin{lemma}\label{lem:prt}
Let $\mathcal F=\{C_1,\dots,C_m\}$ be a set of linear clauses over $X\sqcup Y$, and let $(c_j,A_j)_{j\le s}$ be an exact fractional cover for $\mathcal F$.
Then $\prt_\varepsilon(S_{\mathcal F})\le4s^2/\varepsilon$ for every $\varepsilon\in(0,1)$.
\end{lemma}
The idea of the proof is as follows. We replace each $A_j$ by random rectangles. They cover every point of $A_j$ with
weight~$1$ and every other point with a small weight $2^{-t}$. Since the cover is exact, the total weight is the same at
every point, so we can normalize it to~$1$. For a cover that is not exact, such as a signed combination, this fails.

\begin{proof}
For each $j$, let $h(j)$ be an index such that $C_{h(j)}$ is false on $A_j$. Since $\sum_jc_j1_{A_j}=1$ and all $c_j>0$, every $c_j\le 1$. So the total weight $c:=\sum_jc_j$ is at most $s$. Let $t=\lceil\log_2(2c/\varepsilon)\rceil$,
so that $2^{-t}\le\varepsilon/(2c)$ and $2^t\le4c/\varepsilon$. Write
$A_j=\{(x,y):M^X_jx+M^Y_jy=a_j\}$ with $k_j$ equations. For a matrix $U\in\{0,1\}^{t\times k_j}$ and $u\in\{0,1\}^t$, define a rectangle
\[
\Gamma_{j,U,u}=\{x:UM^X_jx=u\}\times\{y:UM^Y_jy=u+Ua_j\}.
\]
A point $(x,y)$ lies in $\Gamma_{j,U,u}$ exactly when $u=UM^X_jx$ and $U(M^X_jx+M^Y_jy+a_j)=0$.

\emph{Replacing one subspace by rectangles.} Give each rectangle $\Gamma_{j,U,u}$ the weight $2^{-k_jt}$. This is the probability of a~fixed matrix $U$ under the uniform distribution on $\{0,1\}^{t\times k_j}$. Fix a point $(x,y)$ and let $\delta=M^X_jx+M^Y_jy+a_j\in\{0,1\}^{k_j}$. For each $U$ there is exactly one $u$ with $(x,y)\in\Gamma_{j,U,u}$ if $U\delta=0$, namely $u=UM^X_jx$, and none otherwise. So
\[
\sum_{(U,u):\,(x,y)\in \Gamma_{j,U,u}}2^{-k_jt}=\Pr_U\bigl[U\delta=0\bigr]
=\begin{cases}1&\text{if }(x,y)\in A_j,\\ 2^{-t}&\text{otherwise}.\end{cases}
\]
Indeed, if $(x,y)\in A_j$ then $\delta=0$. Otherwise $\delta\ne0$. Then each row $U_r$ of $U$ satisfies $U_r\cdot\delta=0$ with probability exactly $1/2$ and there are $t$ independent rows. So the rectangles of $A_j$ cover every point of $A_j$ with total weight~$1$, and every other point with total weight $2^{-t}$.

\emph{The weights.} We give each rectangle $\Gamma_{j,U,u}$ of $A_j$ the answer $h(j)$ and multiply its weight by $c_j$, so it becomes $c_j2^{-k_jt}$. If a pair (answer, rectangle) arises several times from different $j$ and $(U,u)$, we add the weights. By the previous paragraph, $A_j$ contributes $c_j$ to a point $(x,y)$ if $(x,y)\in A_j$, and $c_j2^{-t}$ otherwise. So at a point $(x,y)$, the subspaces $A_j$ containing $(x,y)$ contribute $\sum_{j:(x,y)\in A_j}c_j=1$ by exactness, and the other subspaces contribute $2^{-t}\sum_{j:(x,y)\notin A_j}c_j=(c-1)2^{-t}$. Hence the total weight is the same number $1+(c-1)2^{-t}$ at every point, and we divide the weights by it:
\[
w_{i,\Gamma}=\bigl(1+(c-1)2^{-t}\bigr)^{-1}\sum_{j:\,h(j)=i}\ \sum_{(U,u):\,\Gamma_{j,U,u}=\Gamma}c_j2^{-k_jt}.
\]
Then $\sum_i\sum_{\Gamma\ni(x,y)}w_{i,\Gamma}=1$ at every point $(x,y)$.

\emph{Correct answers.} Take a point $(x,y)$ in $\mathrm{supp}(S_{\mathcal F})$. Most of its weight comes from the subspaces $A_j$ that contain it. Such a subspace gives the answer $h(j)$, and the clause $C_{h(j)}$ is false on all of $A_j$, in particular at $(x,y)$. So this part of the weight goes to correct answers. Before normalization it equals $1$, so after normalization it equals
\[
\bigl(1+(c-1)2^{-t}\bigr)^{-1}\ge\bigl(1+\varepsilon/2\bigr)^{-1}\ge1-\varepsilon,
\]
where we used $2^{-t}\le\varepsilon/(2c)$. Only the small remaining weight, which comes from the subspaces that do not contain $(x,y)$, may go to wrong answers.

\emph{The objective.} Finally, we bound the total weight. For the subspace $A_j$ there are $2^{k_jt}$ matrices $U$ and $2^t$ vectors $u$, and each pair $(U,u)$ has weight $c_j2^{-k_jt}$. So $A_j$ gives total weight $c_j2^t$. Normalization only decreases the weights, because $c\ge1$. Indeed, at any point the $c_j$ of the subspaces that contain it already sum to~$1$. Therefore
\[
\sum_{i,\Gamma}w_{i,\Gamma}\le\sum_jc_j2^t=c\,2^t\le4c^2/\varepsilon\le4s^2/\varepsilon . \qedhere
\]
\end{proof}

Let $G_n=K_{40n+1,40n+3}$. Let $\mathrm{Search}\text{-}\PM^\oplus_{G_n}$ be the relation of triples $(E_1,E_2,v)$ with $E_1,E_2\subseteq E$ and $v$ a~vertex whose degree in the graph $(V,E_1\oplus E_2)$ is not $1$. Here $E_1$ and $E_2$ are the inputs of the two players. We identify an assignment $x=(x_e)_{e\in E}$ with the set $E_1=\{e:x_e=1\}$, and an assignment $y=(y_e)_{e\in E}$ with the set $E_2=\{e:y_e=1\}$. Then $x\oplus y$ is the indicator vector of $E_1\oplus E_2$. Let $\mathrm{Disj}_n$ be set disjointness on $n$ bits. We will need the following three results.

\begin{remark}[{\cite[Remark~6.3]{HittingFull}}]\label{rem:merge}
Let $S\subseteq\mathcal X\times\mathcal Y\times O$ be a relation, and let $\phi\colon O\to O'$ be any map. Let $S^\phi=\{(x,y,\phi(o)):(x,y,o)\in S\}$ be the relation obtained by merging the answers in each set $\phi^{-1}(o')$ into the single answer $o'$. Then $\prt_\varepsilon(S^\phi)\le\prt_\varepsilon(S)$ for every $\varepsilon\in(0,1)$. Indeed, if the weights $w_{o,\Gamma}$ satisfy the conditions for $S$, then the weights $w'_{o',\Gamma}=\sum_{o\in\phi^{-1}(o')}w_{o,\Gamma}$ satisfy them for $S^\phi$ and have the same total. The first condition holds because we only regroup the sum. The second holds because $\mathrm{supp}(S^\phi)=\mathrm{supp}(S)$, and every answer $o$ that is correct for $(x,y)$ in $S$ gives an answer $\phi(o)$ that is correct for $(x,y)$ in $S^\phi$.
\end{remark}

\begin{theorem}[{\cite[Theorem~6.8]{HittingFull}}]\label{thm:search-disj}
There is a constant $\varepsilon_0\in(0,1)$ such that for all $n$,
\[
\prt_{1/3}(\mathrm{Disj}_n)\le\prt_{\varepsilon_0}(\mathrm{Search}\text{-}\PM^\oplus_{G_n}).
\]
\end{theorem}

\begin{theorem}[\cite{Raz92,JK10}]\label{thm:disj}
$\log_2\prt_{1/3}(\mathrm{Disj}_n)=\Omega(n)$.
\end{theorem}

\begin{theorem}\label{thm:fhlower}
There are constants $c>0$ and $n_0$ such that for $n\ge n_0$, every \frachit{} refutation of $\PM_{G_n}$ has at least $2^{cn}$ terms.
\end{theorem}
\begin{proof}
\emph{Step 1: an exact fractional cover.} Let $(c_j,D_j)_{j\le s}$ be a \frachit{} refutation of $\PM_{G_n}$ with all $c_j>0$. Substitute $z_e=x_e\oplus y_e$ with new variables $x_e,y_e$, and let $X=\{x_e\}$ and $Y=\{y_e\}$. The term $D_j$ fixes $z_e=b_e$ for $e$ in a set $I_j$ of edges. So it becomes the nonempty affine subspace $A_j=\{(x,y):x_e+y_e=b_e,\ e\in I_j\}$, and $1_{A_j}(x,y)=\chi_{D_j}(x\oplus y)$. Hence $\sum_jc_j1_{A_j}=1$. For a clause $C$ of $\PM_{G_n}$, let $C^\oplus$ be $C$ with each $z_e$ replaced by $x_e\oplus y_e$, and let $\PM^\oplus_{G_n}=\{C^\oplus\}$. The literal $z_e$ becomes the equation $x_e+y_e=1$ and the literal $\bar z_e$ becomes the equation $x_e+y_e=0$ over $\F_2$. So these are linear clauses. If $D_j$ extends the falsifying assignment of a clause $C$ of $\PM_{G_n}$, then $C^\oplus$ is false on $A_j$. So $(c_j,A_j)_{j\le s}$ is an exact fractional cover for $\PM^\oplus_{G_n}$. \Cref{lem:prt} gives $\prt_{\varepsilon_0}(S)\le4s^2/\varepsilon_0$ for its clause-search relation $S$.

\emph{Step 2: grouping the answers.} Group the clauses of $\PM^\oplus_{G_n}$ by vertex: $\mathrm{ALO}^\oplus_v$ and the $\mathrm{AMO}^\oplus_{v,e,e'}$ with
distinct edges $e,e'$ at $v$. Two distinct edges share at most one end, so the groups are disjoint. Let $\phi$ map each clause to the vertex of its group. A clause of the group of $v$ is
false at $(E_1,E_2)$ exactly when the degree of $v$ in $E_1\oplus E_2$ is $0$ (ALO) or at least $2$ (AMO). So $S^\phi$ is
$\mathrm{Search}\text{-}\PM^\oplus_{G_n}$. By \Cref{rem:merge,thm:search-disj},
$\prt_{1/3}(\mathrm{Disj}_n)\le4s^2/\varepsilon_0$. By \Cref{thm:disj}, $\log_2(4s^2/\varepsilon_0)\ge c'n$ for a
constant $c'>0$ and all large $n$. Since $\log_2(4s^2/\varepsilon_0)=2\log_2s+\log_2(4/\varepsilon_0)$, this gives
\[
\log_2s\ge\frac{c'}2\,n-\frac12\log_2\frac4{\varepsilon_0}.
\]
The last term is a constant. So $s\ge2^{cn}$ for any $c<c'/2$ and all large $n$.
\end{proof}

\subsection{The separation}

\begin{corollary}\label{cor:fhsh}
\frachit{} does not polynomially simulate \signedhit, \weightedhit{} or \signedfrachit. \hit{} does not polynomially simulate \signedhit{} or \weightedhit. Precisely:
\begin{itemize}
\item $\PM_{G_n}$ has $N_n=(40n+1)(40n+3)$ variables and $O(n^3)$ clauses.
\item It has \signedhit{} refutations with $O(n^6)$ terms.
\item Every \frachit{} refutation of $\PM_{G_n}$, and in particular every \hit{} refutation, has $2^{\Omega(n)}=2^{\Omega(\sqrt{N_n})}$ terms.
\end{itemize}
\end{corollary}
\begin{proof}
The upper bound is \Cref{thm:pmsigned} with $a=40n+1$: it gives $4a^2b^4=O(n^6)$ terms of width at most $2b=O(n)$ with weights $\pm1$. The lower bound is \Cref{thm:fhlower}. Every \hit{} refutation is a \frachit{} refutation. Every \signedhit{} refutation is a \weightedhit{} and a \signedfrachit{} refutation.
\end{proof}

The separation of \hit{} from \signedhit{} also follows directly from \Cref{prop:php}: the bijective pigeonhole principle requires exponential-size tree-like Resolution refutations~\cite{Haken1985,MiksaNordstrom2024}, whereas tree-like Resolution quasi-polynomially simulates \hit{}~\cite{HittingFull}, so every \hit{} refutation of $\PM_{K_{n,n+1}}$ must have superpolynomial size.

\section{\modhit{p}}
\label{sec:modp}

The systems \modhit{p} are separated by degree bounds.

The following result is due to Buss, Grigoriev, Impagliazzo and Pitassi~\cite{BGIP}. We state it as it is quoted in~\cite[proof of Theorem~7.3]{PR}. There $\mathrm{NS}_\F(F)$ is the minimum degree of an NS refutation of $F$ over $\F$, with the degree of $q\cdot\chi_C$ counted as $\deg q+\deg\chi_C$, as in \Cref{sec:prelim}.

\begin{theorem}[\cite{BGIP}, see {\cite[proof of Theorem~7.3]{PR}}]\label{thm:pr}
For each positive integer $n$ and each prime $p$ there is a constant-width linear-size unsatisfiable CNF formula $\mathrm{MOD}^n_p$ satisfying:
\begin{enumerate}[(1)]
\item for each field $\F$ of characteristic $p$, $\mathrm{NS}_\F(\mathrm{MOD}^n_p)\le O(1)$, and
\item for each field $\F$ of characteristic $q\ne p$, $\mathrm{NS}_\F(\mathrm{MOD}^n_p)=\Omega(n)$.
\end{enumerate}
\end{theorem}

\begin{corollary}\label{cor:modp}
Let $p\ne q$ be primes, and let $F=\mathrm{MOD}^n_p$ be the CNF of \Cref{thm:pr}. Then:
\begin{enumerate}[(a)]
\item $F\circ\oplus$ has a \modhit{p} refutation of size $n^{O(1)}$;
\item for a constant $c>0$ and all large $n$, every \modhit{q} refutation of $F\circ\oplus$, and every \weightedhit{} refutation of it, has at least $(4/3)^{cn}$ terms.
\end{enumerate}
So neither \modhit{q} nor \weightedhit{} polynomially simulates \modhit{p}.
\end{corollary}
\begin{proof}
(a) The CNF $F$ has constant width and $O(n)$ variables and clauses. By \Cref{thm:pr}(1), it has an NS refutation $\sum_Cq_C\chi_C\equiv1\pmod B$ over $\F_p$ of constant degree $d$. Write each $\ML(q_C)$ as a linear combination of multilinear monomials. A monomial $\prod_{k\in S}t_k$ is the indicator of the partial assignment that sets all $t_k$ with $k\in S$ to~$1$. So its product with $\chi_C$ is, on $\{0,1\}^N$, either $0$ or the indicator of a weakening of $C$ of width at most~$d$. This gives a \modhit{p} refutation of $F$ of width at most $d$ with $n^{O(1)}$ terms. By \Cref{lem:lift}, $F\circ\oplus$ has one with at most $2^{d}$ times as many terms.

(b) By \Cref{thm:pr}(2), for some constant $c>0$ and all large $n$, $F$ has no $\F_q$-NS refutation of degree $cn-1$. By \Cref{lem:degtosize}, every \modhit{q} refutation of $F\circ\oplus$ has at least $(4/3)^{cn}$ terms. By \Cref{lem:modp}, a \weightedhit{} refutation with $s$ terms gives a \modhit{q} refutation with at most $s$ terms.
\end{proof}

\section{\hit{} with affine subspaces}
\label{sec:affine}

In this section we replace subcubes by affine subspaces of $\F_2^n$.

Recall from \Cref{sec:fhsh} that a \emph{linear clause} is a disjunction of linear equations over $\F_2$, and that its falsifying set is an affine subspace. A \emph{$\HitX$ refutation} of a CNF $F$ is a set of linear clauses whose falsifying sets partition $\{0,1\}^n$. Each falsifying set must lie inside the falsifying set of some clause of $F$. In~\cite[Definition~2.11]{HittingFull} this condition is syntactic: each linear clause must contain a clause of $F$. The two definitions are polynomially equivalent. Indeed, if the falsifying set $A$ of a linear clause is defined by equations $g_j=a_j$ and lies inside the falsifying set of a clause $C$ of $F$, then the linear clause $C\lor\bigvee_j(g_j=1+a_j)$ contains $C$ and has the same falsifying set~$A$. The proof system $\ResX$ works with linear clauses. It has a resolution rule on a linear form and a weakening rule~\cite{ItsyksonSokolov}.

Filmus et al.~\cite[Proposition~4.18]{HittingFull} showed that $\HitX$
polynomially simulates tree-like $\ResX$. We prove the converse up to
a quasi-polynomial loss (\Cref{cor:resx}).
The key step is to construct a parity decision tree of quasi-polynomial
size that finds the part containing a given assignment. This settles
Sherif's conjecture on affine partitions (\Cref{thm:affine-pdt}).
Each leaf then identifies a falsified clause of $F$. Reading the tree
from the leaves to the root gives the desired refutation.

In \Cref{sec:affine-ef} we present a sketch of Yang's proof that Extended
Frege polynomially simulates $\HitX$ (the proof was communicated to us by the author)~\cite{YangEF}.
There we use a counting argument to avoid constructing the tree.

\subsection{Parity decision trees for affine partitions}

A \emph{parity decision tree} (PDT) is a binary tree whose internal nodes
query linear forms over $\F_2$. It \emph{refines} a partition
$A_1,\ldots,A_m$ if on input $x$ it outputs the unique $i$ with $x\in A_i$.
Sherif~\cite[Conjecture~5.1.3]{Sherif} conjectured that
$2^{\poly(\log m,\log n)}$ leaves suffice for every
partition of $\F_2^n$ into $m$ affine subspaces.

\begin{theorem}\label{thm:affine-pdt}
Every partition of $\F_2^n$ into $m$ nonempty affine subspaces
has a PDT refinement with at most $2^{O(\log^3 m)}$ leaves.
Given a system of independent equations for each part, we can construct
such a tree in time $2^{O(\log^3 m)}\poly(m,n)$.
\end{theorem}

The tree is built recursively. One call works as follows.
Consider a partition of an affine space $W\subseteq\F_2^n$ into
$k\ge2$ nonempty affine subspaces. Let $U$ be a largest part and let
$d$ be its codimension in $W$. Since $2^d=|W|/|U|\le k$, we can test
membership in $U$ with at most $\log_2 k$ queries. We may query affine
forms on $W$, since each extends to an affine form on $\F_2^n$
and a constant term merely relabels the answers.

Let $g_1(x)=0,\ldots,g_d(x)=0$ be independent affine equations defining
$U$ in $W$. For each $x\in W$, let
\[
  \pi(x)=(g_1(x),\ldots,g_d(x))
\]
be the vector of answers to these $d$ queries. In particular,
$\pi(x)=0$ if and only if $x\in U$. We say that an answer vector $y$ is
\emph{consistent} with a part $C$ if $\pi(x)=y$ for some $x\in C$,
that is, if $y\in\pi(C)$.

Any parity of the $d$ answers is an affine form in $x$, so we can
query it in one step. If the parity is $1$, we can discard $U$ and
recurse immediately. We choose the parity so that if it is $0$,
learning the full answer vector rules out many parts.

\begin{lemma}\label{lem:split}
Let an affine space $W$ be partitioned into $k\ge2$ nonempty affine
subspaces. Let $U$ be a largest part, let $d$ be its codimension in $W$,
and let $\pi:W\to\F_2^d$ be an affine map with $\pi^{-1}(0)=U$.
Then there is a nonzero linear form $\ell$ on $\F_2^d$ such that
$\ell(y)=1$ whenever $y$ is consistent with more than $dk/(d+1)$ parts.
\end{lemma}
\begin{proof}
Let $H$ be the set of all such vectors $y$. If $H$ is empty, any nonzero
$\ell$ works. Otherwise, we first show that some part $C$ is consistent
with every vector in $H$.

Choose at most $d+1$ vectors of $H$ that affinely span it. This is
possible: take any $y_0\in H$ and add a basis of the differences $y-y_0$,
$y\in H$, which has at most $d$ elements. Each chosen vector is consistent
with more than $dk/(d+1)$ parts, so it rules out fewer than
$k-dk/(d+1)=k/(d+1)$ parts. Together the at most $d+1$ chosen vectors rule
out fewer than $k$ parts. So some part $C$ is consistent with
all the chosen vectors. In other words, $\pi(C)$ contains the chosen
vectors. Since $\pi$ is affine, $\pi(C)$ is an affine subspace and
therefore contains all of $H$.

The zero vector is consistent only with $U$, and $1\le dk/(d+1)$ because
$d\ge1$ and $k\ge2$. So $0\notin H$. Since
$H$ is nonempty and $\pi(U)=\{0\}$, we have $C\ne U$. Thus
$0\notin\pi(C)$, and one of the equations defining $\pi(C)$ must
have the form $\ell(y)=1$. This equation holds throughout $H$.
\end{proof}

\begin{proof}[Proof of \Cref{thm:affine-pdt}]
At each call, restrict the partition to the current domain $W$ and
let $k$ be the number of nonempty parts. If $k=1$, output the original
label of the remaining part. Otherwise choose a largest part $U$ and
define $\pi$ as above. Let $\ell$ be as in \Cref{lem:split}.
First query $\ell(\pi(x))$.
\begin{itemize}
\item If the answer is $1$, then $x\notin U$ since $\ell(0)=0$.
      Recurse immediately on at most $k-1$ parts.
\item If the answer is $0$, recover $\pi(x)$ with $d-1$ more queries.
      Choose any $g_j$ occurring in the parity and query all the other
      $g_i$. Together with the first answer, these determine $g_j(x)$.
      Recurse on the inputs with this answer vector. By the lemma,
      at most $dk/(d+1)$ parts remain.
\end{itemize}
In either case $k$ decreases, so the procedure terminates.

\smallskip
\noindent\textbf{Number of leaves.}
Recall that $m$ is the number of parts of the original partition. In each call, $k\le m$ is the current number of parts and $d\le\log_2k$ is the codimension of the largest part.
On a root-to-leaf path, let $t$ count the calls in which the first
answer is $0$. Each rules out at least a $1/(d+1)$ fraction of the
remaining parts, and $d\le\log_2 m$. So after these $t$ calls at most
$m(1-1/(1+\log_2 m))^t$ parts remain. At least one part always remains.
Hence
\[
  1\le m\left(1-\frac{1}{1+\log_2 m}\right)^t
    \le m e^{-t/(1+\log_2 m)}.
\]
Thus $t=O(\log^2 m)$. To specify the path, record the position of
each of these $t$ calls and its answer vector $\pi(x)$. At all other
calls we take the $1$-branch or stop at a leaf. Each record takes
$O(\log m)$ bits, since the path has at most $m$ calls and $2^d\le m$.
Hence $O(\log^3 m)$ bits specify a leaf, giving at most $2^{O(\log^3 m)}$
leaves.

\smallskip
\noindent\textbf{Running time.}
For each of the $2^d\le k$ vectors $y$ and each part $C$, Gaussian
elimination decides whether $\pi(x)=y$ has a solution in $C$. This
gives $H$. If $H\ne\varnothing$, we solve the equations $\ell(y)=1$
for $y\in H$ with the coefficients of $\ell$ as unknowns. Thus each
call takes $\poly(m,n)$ time. Each call starts at a
distinct node of the tree, which has $2N-1$ nodes if it has $N$ leaves.
So the total time is $(2N-1)\cdot\poly(m,n)=2^{O(\log^3 m)}\poly(m,n)$.
\end{proof}

\begin{remark}
The theorem bounds the size of the PDT, not its depth: for instance, the $n+1$ parts $\{x : x_1 = \cdots = x_{i-1} = 0,\ x_i = 1\}$ ($1\le i\le n$) and $\{0^n\}$ have a refinement with $n+1$ leaves, yet every refining PDT has depth $n$.
\end{remark}

\subsection{Consequences}

\begin{corollary}\label{cor:resx}
Tree-like $\ResX$ quasi-polynomially simulates $\HitX$. Precisely, let $F$ be a CNF with a $\HitX$ refutation with $m$ nonempty falsifying sets. Let $N$ be the number of leaves given by \Cref{thm:affine-pdt}. Then $F$ has a tree-like $\ResX$ refutation with at most $3N-1$ lines. It can be computed in time $\poly(\text{input size})\cdot 2^{O(\log^3 m)}$.
\end{corollary}
\begin{proof}
Let $A_1,\dots,A_m$ be the falsifying sets of the linear clauses of the refutation. We drop tautological clauses, whose falsifying sets are empty. Each $A_i$ lies inside the falsifying set of a clause $C_i$ of $F$, and the $A_i$ partition the cube. By \Cref{thm:affine-pdt}, a PDT with $N$ leaves refines this partition. Each leaf lies in some $A_i$, so it falsifies $C_i$.

We now convert this tree into a proof. Let $v$ be a node, and let $q_j(x)=b_j$ be the answers on the path to $v$. Attach to $v$ the linear clause $D_v=\bigvee_j\bigl(q_j(x)=1+b_j\bigr)$, which asserts that ``$x$ does not reach $v$''. At a leaf with label $i$, $C_i$ implies $D_v$, so one weakening step derives $D_v$ from $C_i$. At an internal node querying $q$, the clauses of the two children are $D_v\lor(q=0)$ and $D_v\lor(q=1)$, from which one resolution step on $q$ derives $D_v$. At the root, $D_v$ is the empty clause. The proof uses $N$ input clauses, $N$ weakenings, and $N-1$ resolution steps, for a total of at most $3N-1$ lines.

Every query splits its domain, so the depth is at most $n$, and each $D_v$ has $O(n^2)$ bits. Weakening can be checked by Gaussian elimination. With the running time of \Cref{thm:affine-pdt}, this gives the claimed time.
\end{proof}

Together with \cite[Proposition~4.18]{HittingFull}, $\HitX$ and tree-like $\ResX$ are quasi-polynomially equivalent. This is the same relation as between \hit{} and tree-like Resolution.

\subsection{Extended Frege}\label{sec:affine-ef}

Filmus et al.~\cite{HittingFull} showed that Extended Frege polynomially simulates \hit{} and several of its variants, while noting that their argument does not work for $\HitX$. The following theorem closes this gap.

\begin{theorem}[\cite{YangEF}]\label{thm:ef-hitx}
\emergencystretch=2em
Extended Resolution, and hence Extended Frege, polynomially simulates $\HitX$. Precisely, given a $\HitX$ refutation of a CNF, one can construct an Extended Resolution refutation of it. If $L$ is the bit length of the input, the output has at most $2^{84}L^{23}$ bits.
\end{theorem}
\begin{proof}[Proof sketch]
The full proof is in~\cite{YangEF}, where the bound $2^{84}L^{23}$ is checked in Lean~4. We describe its idea. Extended Frege and Extended Resolution are polynomially equivalent~\cite{CookReckhow79}, so it suffices to build an Extended Frege refutation.

Let $A_1,\dots,A_m$ be the affine subspaces of the refutation. Each $A_i$ lies inside the falsifying set of an input clause $C_i$. For a prefix $\rho\in\{0,1\}^j$, let $S_j(\rho)$ be the number of pairs $(i,y)$ with $y\in\{0,1\}^{n-j}$ and $(\rho,y)\in A_i$. Gaussian elimination writes the number of such $y$ for a fixed $i$ as a fixed power of two times a consistency bit, and this bit is a small circuit in $\rho$. So $S_j(\rho)$ is computed by a circuit of polynomial size, and Extended Frege proves the recurrence
\[
S_j(\rho)=S_{j+1}(\rho0)+S_{j+1}(\rho1)
\]
with polynomial-size proofs. Since the $A_i$ partition the cube, the true value is $S_j(\rho)=2^{n-j}$. Extended Frege cannot check this for all exponentially many prefixes, so the proof follows single paths. The comparisons use the monotonicity of binary addition~\cite[Lemma~2]{Buss87}.
\begin{itemize}
\item \emph{No prefix is overfull.} Suppose $S_j(\rho)>2^{n-j}$. By the recurrence one child is overfull, and an extension variable chooses it. Following this single path to depth $n$ gives a point counted at least twice. This contradicts the disjointness of the $A_i$, which has short proofs by row combinations. So Extended Frege proves $S_j(\rho)\le2^{n-j}$ with a proof of polynomial size.
\item \emph{Saturation along $x$.} Let $x=(x_1,\dots,x_n)$ be the variables of the CNF. We assume that $x$ satisfies all its clauses and derive a contradiction. At the root, $S_0=\sum_i|A_i|=2^n$ is a fixed number. If $S_t(x_{\le t})=2^{n-t}$, then both children are at most $2^{n-t-1}$ and sum to $2^{n-t}$, so both equal $2^{n-t-1}$. At depth $n$ this gives $x\in A_i$ for some $i$. But then $x$ falsifies the input clause $C_i$, a contradiction.
\end{itemize}
Every step uses circuits and proofs of size polynomial in the input.
\end{proof}

A related prefix recurrence for running counts appears in~\cite{ChedeChewShukla24}. The new part of~\cite{YangEF} is the combination of the affine rank and consistency proofs with the single-path descent and the saturation along~$x$.

\section{Open problems}
\label{sec:open}

\begin{enumerate}
\item \emph{Constant-width formulas.} The separations of \frachit{} from \signedhit, and of \hit{} from \signedhit, use formulas of unbounded width (\Cref{cor:fhsh}). Do they hold for a family of constant width?
\item \emph{\hit{} versus \hit$[2]$.} In the system \hit$[k]$ of~\cite{HittingFull}, a refutation is a list of weakenings of clauses such that every assignment falsifies at least one and at most $k$ of them. Does \hit{} polynomially simulate \hit$[2]$? This question of~\cite{HittingFull} remains open.
\item \emph{\modhit{p}.} How does \modhit{p} compare with \frachit{} and \signedfrachit, for a fixed prime $p$?
\end{enumerate}

\section*{AI Methodology}
\addcontentsline{toc}{section}{AI Methodology}
\label{sec:ai}
We~follow the recommendations of~the working group report~\cite{AITCS2026} and~use its template for~this section.

\begin{center}
\begin{tabular}{@{}ll@{}}
\toprule
Activity & AI used\\
\midrule
Asking the research question & No\\
Coming up with the approach & Yes\\
Proof development & Yes\\
Writing and exposition & Yes\\
Checking for bugs & Yes\\
Other supporting tasks & Yes\\
\bottomrule
\end{tabular}
\end{center}

\paragraph{Details.}
We~used OpenAI ChatGPT Astra 6 and 6.1 and Anthropic Claude Opus 5.5  to~develop candidate proofs, check sources and draft the text. We used Claude  to~restructure the paper and rewrite its exposition, including the abstract and the introduction.
This assistance affected both the mathematical arguments and their presentation throughout the paper.
The authors interpreted the results generated by the AI agents and
put substantial effort into making the exposition accessible and the
proofs easy to follow.
The authors are responsible for all statements.

\clearpage
\bibliographystyle{alphaurl}
\bibliography{biblio}

\end{document}